\documentclass[9pt,a4paper,twocolumn]{extarticle}
\usepackage[margin=1.6cm,columnsep=0.6cm]{geometry}
\usepackage{authblk}
\usepackage[font=small,labelfont=bf]{caption}
\usepackage[authoryear,round]{natbib}
\usepackage{soul}
\usepackage{graphicx}
\usepackage{amsbsy}
\usepackage{amssymb}
\usepackage{amsmath}
\usepackage{latexsym}
\usepackage{verbatim}
\usepackage{tabularx}
\usepackage{xcolor}
\usepackage{placeins}
\usepackage{subfig}
\usepackage{tikz}

\usepackage{txfonts}
\usepackage{bm}
\usepackage{grffile}
\usepackage[colorlinks=true,urlcolor=blue,linkcolor=blue,citecolor=blue]{hyperref}

\title{Supervised inversion of Stokes profiles in Hanle-Zeeman regime}
\author[1,2]{Pietro Benedusi}
\author[1,2]{Melanie Tonarelli}
\author[1,2]{Simone Riva}
\author[1,2]{Gioele Janett}
\author[1,2]{Fabio Riva}
\author[1,2]{Luca Belluzzi}
\affil[1]{Istituto ricerche solari Aldo e Cele Dacc\`o (IRSOL), Faculty of Informatics, Universit\`a della Svizzera italiana, Locarno, Switzerland}
\affil[2]{Euler Institute, Faculty of Informatics, Universit\`a della Svizzera italiana, Lugano, Switzerland}
\affil[ ]{\texttt{pietro.benedusi@usi.ch}}
\date{}

\begin{document}

\twocolumn[{
\begin{@twocolumnfalse}
\maketitle
\begin{abstract}
Inferring the weak magnetic fields of the outer solar atmosphere remains a major challenge in solar physics. 
A promising diagnostic tool is the magnetic sensitivity of scattering polarization signals in strong resonance lines.
Exploiting these signals through classical spectropolarimetric inversion techniques remains methodologically and computationally challenging.
We aim to develop an efficient method to infer the stratified solar magnetic field vector, from Hanle and Zeeman signatures in the polarization of strong resonance lines.
We present the first supervised neural network pipeline for inverting scattering polarization signals. 
The network predicts the stratified magnetic field vector through Gaussian distributions, whose variances quantify uncertainties. 
We trained the network on a synthetic dataset of 10\,000 random magnetic field configurations and corresponding emergent Stokes profiles computed with the TRIP code. As a first application, we considered the Ca~{\sc i} line at 4227\,{\AA}, modelled in a 1D plane-parallel atmosphere, accounting for the Zeeman effect, scattering polarization, and partial frequency redistribution (PRD).
To improve inference accuracy and explainability, we extracted physically motivated features from the input Stokes profiles and injected them into the network fully connected trunk, bypassing the convolutional encoder.
Assuming a known thermal stratification, the network recovers, in less than a millisecond per spectrum, the height-dependent magnetic field vector, exhibiting good robustness to noise.
Additional tests assessed the contribution of the injected features, underscored the importance of accurately modeling PRD effects, and revealed ambiguities in the inferred transverse magnetic field. The predicted variance is effective in quantifying uncertainties and identifying the height ranges to which the emergent Stokes profiles are most sensitive.
The proposed method is computationally efficient in training and inference, enabling real-time applications.
Even at moderate photon noise levels, the network accurately retrieves the longitudinal and transverse magnetic field components, together with reliable uncertainty estimates.
\end{abstract}

\vspace{2em}
\end{@twocolumnfalse}
}]

\section{Introduction}
\label{sec:intro}

Spectropolarimetric inversion techniques aim at recovering information on the physical state of the solar atmosphere, especially its magnetic field structure, from observed Stokes parameters \citep[e.g.,][]{del_toro2016}.
While photospheric magnetic fields are
routinely investigated in detail with efficient inversion tools exploiting the Zeeman effect, those in the chromosphere and chromosphere-corona transition region
are difficult
to diagnose \citep[e.g.,][]{delacruz_rodriguez2017}.
This is mainly because the information on the outer solar atmosphere is encoded in a few resonance lines falling in the ultraviolet, where the sensitivity of Zeeman diagnostics drops.
An alternative approach, which does not suffer from such limitation and is gaining increasing attention, is to exploit the magnetic sensitivity of the scattering polarization signals of strong resonance lines via the Hanle effect \citep[e.g.,][]{trujillo_bueno2022}. 
The main inherent difficulty of Hanle diagnostics in optically thick plasmas is the need to %
estimate the anisotropy of the radiation field, which in turn depends on the 3D thermal and density structure of the solar atmosphere.
Further challenges
concern the modeling of scattering polarization in strong resonance lines, which requires solving the radiative transfer (RT) problem for polarized radiation out of local thermodynamic equilibrium (non-LTE conditions), accounting for partial frequency redistribution (PRD) effects in scattering processes.
This RT problem is
inherently non-linear, non-local, high-dimensional, and strongly coupled. 
Its solution in state-of-the-art 3D models of the solar atmosphere is computationally demanding and requires specialized and highly scalable strategies \citep[e.g.,][]{benedusi2023}.

Even neglecting scattering polarization, non-LTE inversions %
remain computationally challenging, as they require repeated evaluations of an expensive forward model. %
For this reason, existing non-LTE inversion codes typically adopt the so-called 1.5D approach, in which 
the synthesis of the emergent radiation is performed by treating each pixel as an independent 1D plane-parallel atmosphere.  
Even within this simplified framework, inversion codes accounting for scattering polarization remain constrained by either simplified atmospheric 
and scattering models %
\citep{AsensioRamos2008},\footnote{\url{https://aasensio.github.io/hazel2}} a-priori assumptions on the thermal stratification of the atmosphere \citep[e.g.,][]{janett2026}, or the limited number of pixels they can process \citep[e.g.,][]{Li2024}. %
An innovative approach to perform 3D non-LTE inversion 
in the Hanle-Zeeman regime has been recently proposed by \citet{Stepan2022}, in the limit of complete frequency redistribution (CRD).
Because of their computational cost, %
such inversion approaches lack providing a reliable uncertainty quantification along 
the inferred quantities.

In the last decade, machine-learning (ML) surrogates have emerged as a fast alternative to classical spectropolarimetric inversions, learning the inverse map from Stokes profiles to atmospheric parameters directly from large datasets of synthetic pairs.
Different ML approaches have been developed for Zeeman diagnostics, including invertible neural networks \citep{osborne2019}, early convolutional architectures \citep{asensio2019stokes}, transformer-based approaches that also address the forward direction \citep{campbell2026transformers,AsensioRamos2025}
and, more recently, conditional flow matching techniques \citep{asensio_ramos2026}.
However, given the challenge of generating sufficiently large and representative training datasets, the ability of ML-based inversion techniques to infer atmospheric parameters from scattering polarization signals in the Hanle-Zeeman regime has not yet been assessed. 
This challenge can now be overcome  with the advent of TRIP,\footnote{\url{https://github.com/pietrobe/TRIP}} the first software tailored to the massively parallel solution of the 1.5D and 3D RT problem for polarized radiation, accounting for scattering polarization and PRD \citep{benedusi20263d}.

In this work, we develop the first supervised learning approach for inferring the height-dependent magnetic field from scattering polarization signals, assuming a fixed and a priori known thermal stratification of the atmospheric model.
We train
a neural network on a synthetic dataset to map emergent Stokes profiles to the stratified magnetic field vector, returned as a Gaussian distribution whose variance quantifies the associated uncertainty. 
To improve performance, physically motivated features extracted from the Stokes profiles bypass the convolutional encoder and are injected directly into the fully connected trunk of the network. 
We assess the pipeline on synthetic spectropolarimetric signals of the Ca~{\sc i} line at 4227\,{\AA}, which appears promising for inferring the magnetic field stratification 
from the photosphere to the lower chromosphere \citep{alsina2018CaI,janett2026}.
The synthetic signals are computed using TRIP in a 1D plane-parallel framework including scattering polarization and PRD effects.

In Sect.~\ref{sec:model}, we present the RT problem which constitutes the forward model of the inversion. In Sect.~\ref{sec:data}, we describe the generation of a large synthetic dataset comprising pairs of
magnetic field configurations and the corresponding emergent Stokes profiles.
In Sect.~\ref{sec:method}, we describe the architecture and the training of the neural network, which learns the inverse map, together with an estimate of its uncertainty.
In Sect.~\ref{sec:results}, we present our results and assess various components of the full pipeline, including the role of injecting physical features, the addition of noise, and the impact of bulk velocities.
In Sect.~\ref{sec:conclusions}, we provide concluding remarks.

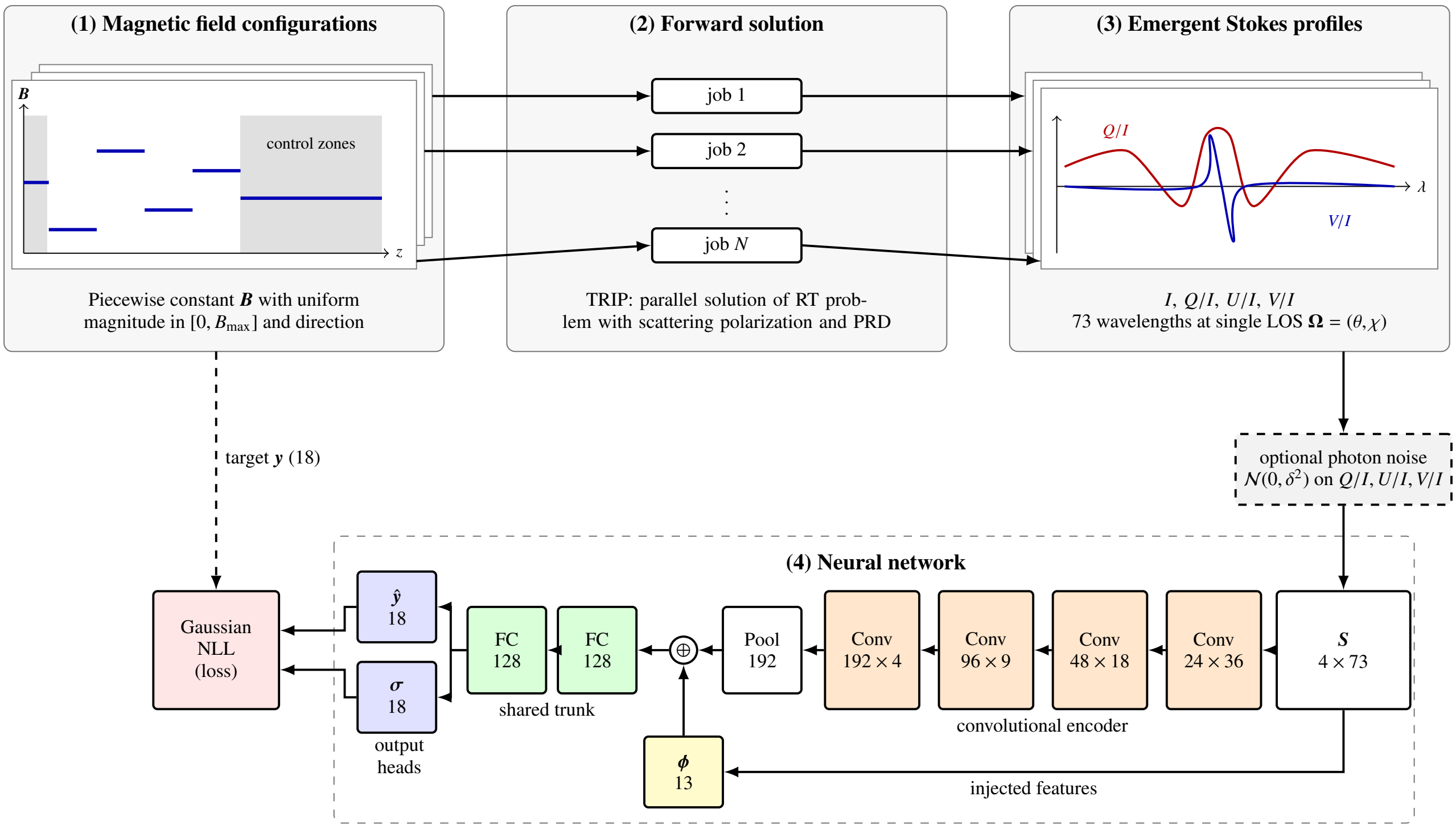
\begin{figure*}[t]
  \centering
  \resizebox{0.95\textwidth}{!}{
\begin{tikzpicture}[
  font=\small,
  panel/.style={draw=black!55, rounded corners=3pt, fill=black!3, minimum width=5.6cm, minimum height=4.4cm},
  ptitle/.style={font=\small\bfseries},
  blk/.style={draw, rounded corners=1.5pt, thick, align=center, inner sep=3pt, font=\footnotesize, fill=white},
  conv/.style={blk, fill=orange!20, minimum width=1.2cm, minimum height=1.5cm},
  fc/.style={blk, fill=green!15, minimum width=1.0cm, minimum height=1.1cm},
  flow/.style={-latex, thick},
  small/.style={font=\footnotesize, align=center}
]

\node[panel] (p1) at (0,0) {};
\node[ptitle] at (0,1.95) {(1) Magnetic field configurations};
\begin{scope}[shift={(-2.55,-0.95)}]
  \draw[black!50, fill=white] (0.2,0.2) rectangle (5.2,2.4);
  \draw[black!50, fill=white] (0.1,0.1) rectangle (5.1,2.3);
  \draw[black!50, fill=white] (-0.15,-0.2) rectangle (5.0,2.2);
  \fill[black!12] (2.76,0) rectangle (4.56,1.75);
  \fill[black!12] (0,0) rectangle (0.3,1.75);
  \draw[->] (0,0) -- (4.65,0);
  \node[font=\scriptsize, anchor=west, inner sep=1.5pt] at (4.68,0) {$z$};
  \draw[->] (0,0) -- (0,1.9) node[above=0.5pt,font=\scriptsize, inner sep=1pt] {$\bm B$};
  \draw[blue!70!black, very thick] (0,0.9) -- (0.32,0.9);
  \draw[blue!70!black, very thick] (0.32,0.3) -- (0.93,0.3);
  \draw[blue!70!black, very thick] (0.93,1.3) -- (1.54,1.3);
  \draw[blue!70!black, very thick] (1.54,0.55) -- (2.15,0.55);
  \draw[blue!70!black, very thick] (2.15,1.05) -- (2.76,1.05);
  \draw[blue!70!black, very thick] (2.76,0.7) -- (4.56,0.7);
  \node[font=\scriptsize] at (3.66,1.4) {control zones};
\end{scope}
\node[small] at (0,-1.7) {Piecewise constant $\bm B$ with
  uniform\\  magnitude in $[0,B_{\max}]$ 
  and direction}
  ;

\node[panel] (p2) at (6.4,0) {};
\node[ptitle] at (6.4,1.95) {(2) Forward solution};
\node[blk, minimum width=1.9cm] (j1) at (6.4,1.05) {job 1};
\node[blk, minimum width=1.9cm] (j2) at (6.4,0.35) {job 2};
\node[small] at (6.4,-0.2) {$\vdots$};
\node[blk, minimum width=1.9cm] (jn) at (6.4,-0.85) {job $N$};
\node[small, text width=6.5cm] at (6.4,-1.7) {TRIP:
parallel solution of RT problem with scattering polarization and PRD
};

\node[panel] (p3) at (12.8,0) {};
\node[ptitle] at (12.8,1.95) {(3) Emergent Stokes profiles};
\begin{scope}[shift={(10.6,-0.95)}]  
  \draw[black!50, fill=white] (-0.4,0.0) rectangle (4.65,2.3);
  \draw[black!50, fill=white] (-0.3,-0.1) rectangle (4.75,2.2);
  \draw[black!50, fill=white] (-0.2,-0.2) rectangle (4.85,2.1);
  \draw[->] (0,0.85) -- (4.5,0.85);
  \node[font=\scriptsize, anchor=west, inner sep=1.5pt] at (4.53,0.85) {$\lambda$};
  \draw[->] (0,0) -- (0,1.75);
  \draw[red!70!black, thick] plot[smooth] coordinates
    {(0.1,1.1) (0.9,1.3) (1.6,0.6) (1.9,1.5) (2.2,1.5) (2.5,0.6) (3.2,1.3) (4.3,1.1)};
  \draw[blue!70!black, thick] plot[smooth] coordinates
    {(0.1,0.85) (1.8,0.85) (1.95,1.5) (2.1,0.85) (2.25,0.15) (2.4,0.85) (4.3,0.85)};
  \node[font=\scriptsize, red!70!black] at (0.75,1.55) {$Q/I$};
  \node[font=\scriptsize, blue!70!black] at (3.6,0.4) {$V/I$};
\end{scope}
\node[small] at (12.8,-1.7) {$I,\,Q/I,\,U/I,\,V/I$\\ 73 wavelengths at single LOS $\bm{\Omega}=(\theta,\chi)$};

\foreach \j/\xa/\ya/\xb/\yb in {j1/2.65/1.05/10.2/1.05, j2/2.55/0.35/10.3/0.35, jn/2.45/-1.05/10.4/-1.05} {
  \draw[flow] (\xa,\ya) -- (\j.west);
  \draw[flow] (\j.east) -- (\xb,\yb);
}

\draw[dashed, rounded corners=3pt, black!55] (1.4,-4.55) rectangle (15.15,-8.2);
\node[ptitle] at (8.3,-4.9) {(4) Neural network};

\node[blk, minimum width=1.7cm, minimum height=1.5cm] (S) at (14.25,-6.0) {$\bm S$\\$4\times73$};
\node[conv] (c1) at (12.6,-6.0) {Conv\\ $24\times36$};
\node[conv] (c2) at (11.15,-6.0) {Conv\\ $48\times18$};
\node[conv] (c3) at (9.7,-6.0)  {Conv\\ $96\times9$};
\node[conv] (c4) at (8.25,-6.0)  {Conv\\ $192\times4$};
\node[blk, minimum width=1.0cm, minimum height=1.1cm] (pl) at (6.85,-6.0) {Pool\\ 192};
\node[circle, draw, thick, inner sep=1pt, fill=white] (cat) at (5.85,-6.0) {$\oplus$};
\node[fc] (f1) at (4.75,-6.0) {FC\\ 128};
\node[fc] (f2) at (3.6,-6.0) {FC\\ 128};
\node[blk, minimum width=1.0cm, minimum height=0.9cm, fill=blue!12] (mu) at (2.2,-5.45) {$\hat{\bm{y}}$\\ 18};
\node[blk, minimum width=1.0cm, minimum height=0.9cm, fill=blue!12] (sg) at (2.2,-6.6) {$\bm\sigma$\\ 18};
\node[blk, minimum width=1.0cm, minimum height=0.9cm, fill=yellow!25] (ft) at (5.85,-7.55) {$\bm\phi$\\ 13};
\draw[flow] (S) -- (c1);
\draw[flow] (c1) -- (c2);
\draw[flow] (c2) -- (c3);
\draw[flow] (c3) -- (c4)
node[pos=-6., below, yshift = -7.5mm, small]
{convolutional encoder};
\draw[flow] (c4) -- (pl);
\draw[flow] (pl) -- (cat);
\draw[flow] (cat) -- (f1);
\draw[flow] (f1) -- (f2)
node[pos=1., below, yshift = -5.5mm, small]
{shared trunk};
\draw[flow] (f2.west) -- ++(-0.2,0) |- (mu.east);
\draw[flow] (f2.west) -- ++(-0.2,0) |- (sg.east)
node[pos=2.4, below, yshift = -4.2mm, small]
{output \\heads};
\draw[flow] (S.south) |- (ft.east) node[pos=0.75, below, small] {injected features};
\draw[flow] (ft.north) -- (cat.south);

\node[blk, minimum width=1.6cm, minimum height=1.5cm, fill=red!10] (L) at (-0.1,-6.0) {Gaussian\\ NLL\\ \footnotesize(loss)};
\draw[flow] (mu.west) -- ++(-0.15,0) |- ([yshift=0.25cm]L.east);
\draw[flow] (sg.west) -- ++(-0.15,0) |- ([yshift=-0.25cm]L.east);

\node[blk, dashed, minimum width=2.3cm, minimum height=0.9cm, fill=gray!10] (nz) at (14.25,-3.7) {optional photon noise\\ \footnotesize $\mathcal N(0,\delta^2)$ on $Q/I,U/I,V/I$};
\draw[flow] (14.25,-2.2) -- (nz.north);
\draw[flow] (nz.south) -- (S.north);
\draw[flow, dashed] (-0.1,-2.2) -- (L.north) node[pos=0.45, right, small] {target $\bm y$ (18)};
\end{tikzpicture}}
  \caption{
  Pipeline of this work. (1)
  Multiple 1D magnetic field configurations
  are generated, where $\bm B$ is piecewise constant across six height zones, for a total of 18 target parameters.
  The magnitude of $\bm B$ is uniformly distributed over $[0,B_{\max}]$ and its direction is isotropically distributed.
  (2)
  By assuming a given 1D thermal stratification,
  the TRIP code solves the forward RT problem in parallel for all generated configurations of $\bm B$, accounting for scattering polarization and PRD effects, and yields the corresponding emergent Stokes profiles.
  (3) For the considered LOS, all emergent Stokes profiles
  are cropped to $73$ wavelengths around the line center. Optionally, Gaussian noise with standard deviation $\delta$ is added to $Q/I$, $U/I$ and $V/I$. 
  (4) The neural network takes as input the emergent Stokes spectrum $\bm{S}$ (four channels $I$, $Q/I$, $U/I$, $V/I$ each sampled at $73$ wavelengths),
  which is processed by a convolutional encoder of four blocks followed by a global average pooling.
  The pooled encoder output is concatenated with a set of features $\bm\phi$ extracted from the input spectrum, which bypass the encoder. The result passes through a shared trunk of two fully connected layers and two linear heads then predict the mean $\hat{y}$ and the log-variance $\log\sigma^2$ of a Gaussian distribution
  for each of the $18$ components of target $\bm y$.
  The network is trained by minimizing the Gaussian negative log-likelihood (NLL) of the true values $\bm{y}$.
  }
  \label{fig:pipeline}
\end{figure*}

\section{Forward problem}
\label{sec:model}

In this section, we present the forward model: the RT problem for polarized radiation, which we solve with the TRIP code to compute emergent Stokes profiles. 
We refer to \citet{benedusi2023} for a detailed description of the solution strategy.

\subsection{Problem formulation}
\label{sec:formulation}

We formulate the problem in a right-handed Cartesian reference system with the $z$-axis directed along the vertical (hereafter, vertical reference system). 
We consider a 1D plane-parallel atmospheric layer extending in height in the range $z \in [z_{\rm{min}}, z_{\rm{max}}]$.
The radiation field is described by the four Stokes parameters, arranged in the Stokes vector $\bm{I}=(I,Q,U,V)^{\rm T}$.
In stationary conditions,
the propagation of a beam of frequency $\nu$ and direction $\bm{\Omega}=(\theta,\chi)$, with $\theta$ the %
inclination with respect to the vertical and $\chi$ the azimuth, measured in the $x$-$y$ plane, counter-clockwise from the $x$-axis, is described by
\begin{equation}
  \mu\,\partial_z\bm{I}(z,\bm{\Omega},\nu) =
  -K(z,\bm{\Omega},\nu)\,\bm{I}(z,\bm{\Omega},\nu)
  + \bm{\varepsilon}(z,\bm{\Omega},\nu),
  \label{eq:RT}
\end{equation}
where $\mu=\cos(\theta)$, $\partial_z$ is the spatial derivative along the vertical,
$K\in\mathbb{R}^{4\times4}$ is the propagation matrix and
$\bm{\varepsilon}\in\mathbb{R}^{4}$ is the emission vector
\citep[e.g.,][]{LL04}. 
The reference direction for positive Stokes $Q$ is always parallel to the $x$-$y$ plane.
Both $K$ and $\bm{\varepsilon}$ depend on the state of the atoms that give rise to
the considered spectral line.
Under non-LTE conditions, the atomic state is, in turn, affected by the radiation field through the statistical equilibrium equations.
The non-LTE RT problem thus consists in finding a self-consistent solution of Eq.~\eqref{eq:RT} and of the statistical
equilibrium equations for the polarized atomic system. 

In this work, we consider a two-level atomic model with unpolarized and infinitely sharp lower level, and we neglect stimulated emission. 
In this case, the statistical equilibrium equations have a closed analytic solution, allowing to relate the emission vector directly to the illuminating radiation through the so-called scattering integral
\begin{align*}
  \bm{\varepsilon}(z,\bm{\Omega},\nu) = {}& k_L(z)\int\!\mathrm{d}\nu'
  \oint\frac{\mathrm{d}\bm{\Omega}'}{4\pi}\,
  R(z,\bm{\Omega}',\bm{\Omega},\nu',\nu)\,
  \bm{I}(z,\bm{\Omega}',\nu') \nonumber\\
  & + \bm{\varepsilon}^{\rm th}(z,\bm{\Omega},\nu),
\end{align*}
where $k_L$ is the frequency-integrated absorption coefficient,
$R$ is the redistribution matrix (encoding the statistical equilibrium equations and %
PRD effects), and $\bm{\varepsilon}^{\rm th}$ is the thermal contribution from
collisionally excited atoms. 
We account for PRD effects, in the general angle-dependent form, using the redistribution matrix as derived by \citet{bommier1997a,bommier1997b}.
The explicit expressions of $K$ and $\bm{\varepsilon}^{\rm th}$ can be found in \citet{riva2023}. 

\subsection{Spectral line, atomic model, and atmospheric model}\label{sec:atmosphere}

We test the inversion approach on the Ca~\textsc{i} line at 4227~\AA, which exhibits the largest scattering
polarization signal in the visible range of the solar spectrum. 
The polarization of this line is sensitive to magnetic fields from the photosphere to the low chromosphere via different mechanisms, namely the Zeeman, Hanle, and magneto-optical effects \citep{alsina2018CaI,janett2026}.
The scattering polarization of Ca~{\sc i} 4227 can be suitably modeled considering a two-level model atom with an unpolarized and infinitely sharp lower level. This is because the line arises from a resonant transition between the long-lived ground level of neutral calcium, with total angular momentum $J=0$ (thus intrinsically unpolarizable), and an excited level, with $J=1$, which is not radiatively coupled to any lower-energy level other than the ground level.

As pointed out by \citet{li2022}, outside highly magnetized solar regions (such as sunspots), the effect of polarization and magnetic fields on the intensity spectrum is negligible, making it possible to decouple the inversion of the Stokes $I$ profile (to obtain the thermal stratification of the atmosphere and consequently the  radiation field anisotropy) from the inversion of the polarization profiles (to obtain the magnetic field).
Alternatively, in a first approximation suited to low spatio-temporal resolution observations, the thermal stratification of semi-empirical 1D plane-parallel 
models can be used to reproduce the emergent intensity profile and provide an estimate of the radiation field anisotropy \citep[see][for Ca~{\sc i}~4227]{janett2026}.
Following this latter strategy, in this work, we adopt the atmospheric stratification of temperature and density from model C of \citet[][hereafter FAL-C]{fontenla1993}, with micro-turbulent velocities from \citet{fontenla1991}.
The stratification of the magnetic field (and bulk velocity field) is not provided by this atmospheric model; a large set of different configurations is generated as explained in Sect.~\ref{sec:data}.

\subsection{Discretization and solution strategy}
\label{sec:setup}
 
The considered atmospheric model is a subset of FAL-C that fully includes the formation region of Ca~{\sc i} 4227\,{\AA}.
It consists of a spatial grid with $N_z=64$ non-uniform heights between $z_{\min}=-100$\,km and $z_{\max}=2210$\,km.
The propagation directions of the radiation $\bm{\Omega}=(\theta,\chi)$ are discretized with a tensor-product grid in $\mu=\cos\theta$ and in the azimuth $\chi$.
We consider $N_\mu\times N_\chi=8\times16=128$ directions: the $\mu$ values for emergent beams are the four Gauss-Legendre nodes in $[0,1]$ ($0.069$, $0.330$, $0.670$, $0.931$) and the azimuths are $\chi_j=(j+\tfrac12)\pi/8$, $j=0,\dots,15$. 
The spectral interval is sampled with $N_\lambda=99$ non-uniform wavelengths within $\pm7$~\AA\ of the line center, with a higher resolution in the core (from $\Delta\lambda=2.6$~m\AA\ at the line center to $\Delta\lambda=1.05$~\AA\ in the far wings). 

Following the solution strategy described in \cite{janett2021b}, we assume that the population of the lower level is a fixed input of the problem. 
This way, $K$, $k_L$ and $\bm{\varepsilon}^{\rm th}$ can be computed a priori, and the whole problem is linear in $\bm{I}$. %
The resulting discretized problem is a large linear system (with size $4\cdot N_z N_\mu N_\chi N_\lambda=3.2\cdot10^6$), which TRIP solves with a Richardson iteration, preconditioned with a physics-based preconditioner \citep{janett2024numerical} obtained from solving the RT problem in the CRD limit with a matrix-free GMRES. This strategy makes the solver efficient and scalable \citep{benedusi2022,benedusi2023}, which is key when building a large dataset, since every sample requires solving one RT problem (Sect.~\ref{sec:resources}).
The formal solution, i.e., the solution of \eqref{eq:RT} given $\bm\varepsilon$ and $K$, is computed with the BESSER method \citep{stepan2013}.
The population of the lower level, as well as the continuum contributions to $K$ and $\bm{\varepsilon}$, are calculated with the RH code \citep{uitenbroek2001}, considering a multi-level atomic model for calcium.

\section{Dataset generation}
\label{sec:data}

In this section, we describe the construction of the training dataset: a collection of input–output pairs, each consisting of a parametrized magnetic stratification and the corresponding synthetic emergent Stokes profiles computed with the forward solver (TRIP).
In the adopted inversion strategy, the thermal stratification, and hence the anisotropy of the radiation field, is fixed by the semi-empirical plane-parallel FAL-C model (see Sect.~\ref{sec:atmosphere}) rather than retrieved from the input intensity spectrum.
For each sample, the three components of $\bm{B}$ are piecewise-constant functions of the height defined over six %
zones, as shown in the first panel of Fig.~\ref{fig:pipeline}.
The four intermediate zones of equal thickness $\Delta z=310$~km cover the region from $60$ to $1300$~km where
the line forms and is sensitive to the magnetic field \citep[e.g.,][]{capozzi2022,janett2025}. The lowest zone
and the highest zone, which cover
the ranges from $-100$ to $60$~km
and from $1300$ to $2210$~km, respectively,
are instead outside the formation region of Ca~{\sc i}~4227: the Stokes profiles carry no information on the magnetic field in these regions, which therefore act as control zones, where the network is expected to recover only the prior information.

We note that the number of zones is a trade-off between expressivity and accuracy of the recovery. More zones describe a more
detailed stratification, but an input spectrum contains only a limited amount of independent information: for a single LOS, a
principal component analysis of noise-free profiles shows that four components per Stokes parameter explain
$99.9\%$ of the variance. With more zones, the additional parameters cannot be constrained and are recovered with
an error close to the prior one, while with fewer zones the stratification becomes more unrealistic, even if the inference is more precise. Using six zones
(four where the line is sensitive and two control zones) is a compromise between the two.

In each zone, each magnetic field component is drawn randomly and independently, with no
correlation between zones and no smoothing at their boundaries.
The distribution of the %
magnetic field is uniform in the modulus $B\in[0,B_{\max}]$ and isotropic, %
that is $\cos\theta_B$, with $\theta_B$ the inclination, is uniform in $[-1,1]$ and the azimuth $\chi_B$ is uniform in $[0,2\pi)$.
The TRIP code is then used to 
solve the forward problem presented in Sect.~\ref{sec:formulation}
for each generated 1D atmospheric model,
providing the corresponding emergent Stokes profiles
(see second and third panels of Fig.~\ref{fig:pipeline}).
This allows us to build a large synthetic dataset of pairs,
each mapping a randomly generated magnetic field configuration to the corresponding emergent Stokes profiles.

\begin{figure*}[t]
  \centering
  \includegraphics[width=\textwidth]{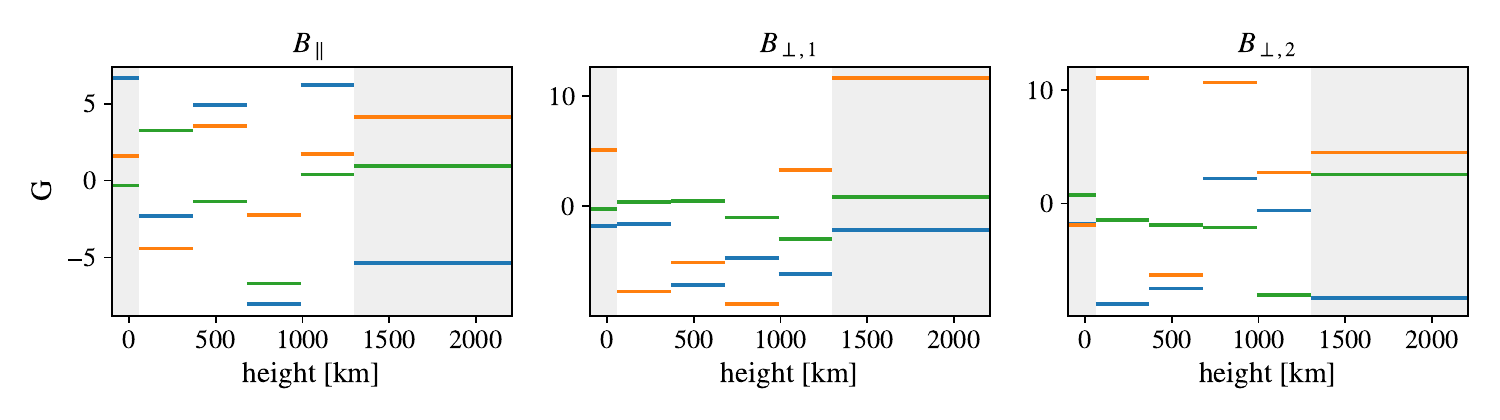}
  \caption{
  The network target for three representative samples of the dataset (one color each): the piecewise-constant magnetic field components in the LOS frame ($\mu=0.67$, $\chi=\pi/16$),
  $B_\parallel$, $B_{\perp,1}$, and $B_{\perp,2}$.
  The shaded regions indicate the two control zones.}
  \label{fig:atmosphere}
\end{figure*}

\section{Network and training}
\label{sec:method}

A network is trained for a single LOS $\bm{\Omega}=(\theta,\chi)$ so that 
this direction is fixed and does not enter the input. 
The output of the network, that is, the magnetic field vector $\bm{B}$, is expressed in the LOS reference system, defined by the following triplet of orthogonal unit vectors
\begin{equation*}
\bm{e}_1=\begin{pmatrix}\sin\theta\cos\chi\\ \sin\theta\sin\chi\\ \cos\theta\end{pmatrix},\quad
  \bm{e}_2=\begin{pmatrix}\cos\theta\cos\chi\\ \cos\theta\sin\chi\\ -\sin\theta\end{pmatrix},\quad
  \bm{e}_3=\begin{pmatrix}-\sin\chi\\ \cos\chi\\ 0\end{pmatrix},
\end{equation*}
where $\bm{e}_1$ points along the LOS, 
$\bm{e}_2$ lies in the vertical plane containing the LOS %
pointing in the direction of increasing $\theta$), and $\bm{e}_3$ is defined so that ($\bm{e}_1, \bm{e}_2, \bm{e}_3$) form in this order a right-handed coordinate system (they represent the standard spherical basis with the polar axis along the vertical).
The magnetic field in the $k$-th zone ($k=1,\dots,6$) is described by
\begin{equation*}
\bm{y}_k=\bigl(B_\parallel,\,B_{\perp,1},\,B_{\perp,2}\bigr)_k=\bigl(\bm{e}_1\cdot\bm{B}_k,\ \bm{e}_2\cdot\bm{B}_k,\ \bm{e}_3\cdot\bm{B}_k\bigr),
\end{equation*}
where $\bm{B}_k=(B_x,B_y,B_z)_k$ is the magnetic field expressed in Cartesian coordinates in the vertical reference system.
The target of the network is the vector $\bm{\hat{y}}=(\bm{\hat{y}}_1,\dots,\bm{\hat{y}}_6)\in\mathbb{R}^{18}$ of the reconstructed field with the corresponding uncertainty $(\bm{\sigma}_1,\dots,\bm{\sigma}_6)\in\mathbb{R}^{18}$, as shown in Fig.~\ref{fig:atmosphere}. 
The input of the network is the spectrum
$\bm{S}=(I,Q/I,U/I,V/I)\in\mathbb{R}^{292}$ composed of the emergent Stokes profiles restricted to the spectral window of $\pm1\,\AA$ around the line center (i.e., only 73 of the 99 wavelengths).
An example of input spectrum is shown in Fig.~\ref{fig:profiles}.
We note that the intensity $I$ is not sensitive to the considered $\bm{B}$, but only to bulk velocities
(see Sect.~\ref{sec:e9}).

To account for a possibly noisy input, as in real observations, we add a Gaussian white noise with standard deviation $\delta$ to $Q/I$, $U/I$ and $V/I$, before entering the network.
The noise is added to the training profiles with a new realization at each epoch, while the validation and test sets have a single fixed realization. We note that our simplified approach provides a first-order assessment of the impact of noise, without introducing the additional complexity associated with a realistic wavelength-dependent noise model.

Inputs and targets are normalized with the mean and standard deviation computed on the training set so that all the quantities fed into and predicted by the network have zero mean and unit variance, that is, they are of order one.
Consequently, the errors on the different targets can be compared and combined in the loss, as shown in more detail in Appendix~\ref{app:norm}.

\subsection{Physically motivated injected features}
\label{sec:wfa}

Strong resonance lines, such as Ca~{\sc i} 4227, typically show complex scattering polarization profiles, with broad lobes in the wings and sharp peaks and 
dips at the line center and in the near wings.
From the input spectrum $\bm{S}$, we extract a subset of such features (i.e., absolute or relative extrema in the Stokes profiles), which are then further processed and propagated through the network via a pathway that bypasses the convolutional encoder.
Such physically motivated features, labeled as $\bm{\phi}(\bm{S})$, are directly injected into the fully connected trunk of the network.
This design is motivated by the fact that convolutional layers exploit structures along the spectral axis, whereas the extracted features are isolated scalars with no neighbors to exploit. Passing them through convolutional layers could dilute their information. Injecting them at the fully connected stage lets them be combined directly with the learned convolutional representation. These injected features thus give the network a physically interpretable head start while leaving to the network the learning of the remaining mapping that these features do not capture.

\begin{figure*}[t]
  \centering
  \includegraphics[width=\textwidth]{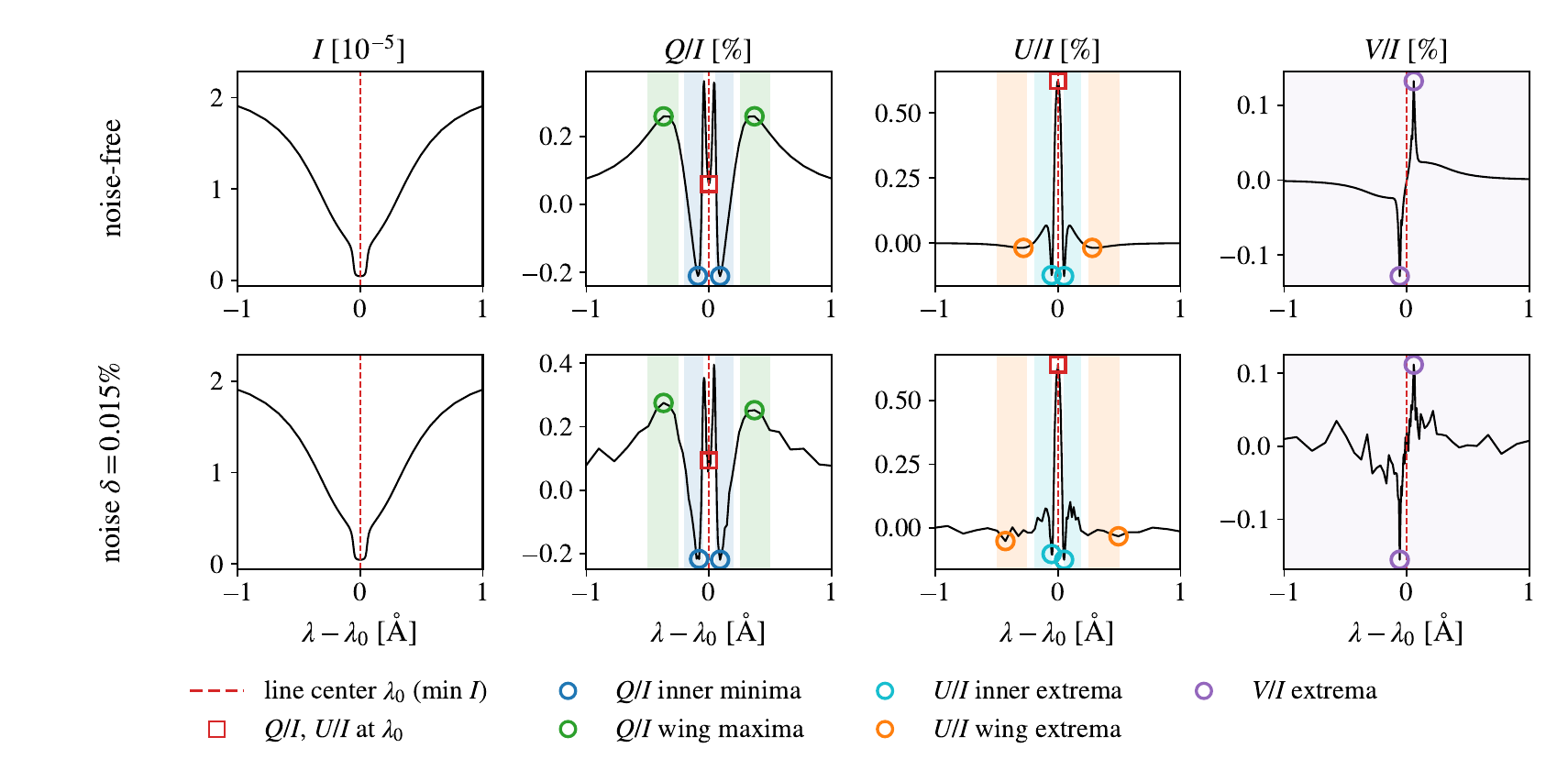}
  \caption{The network input spectrum  for a representative sample of the dataset for the noise-free (top row)
  and noisy $\delta=0.015\%$ (bottom row) cases, in the spectral window $|\lambda-\lambda_0|<1$~\AA\ and for $\mu=0.67$.
  The dashed line indicates $\lambda_0$, while circles and squares mark the injected features $\bm{\phi}(\bm{S})$. The shaded bands are the wavelength ranges where the injected features extrema are searched.
  }
  \label{fig:profiles}
\end{figure*}

The physically motivated features are identified in the input spectrum $\bm S$ as follows.
First, the line center $\lambda_0$ is determined for each sample as the wavelength of minimum $I$, so that the features are robust to Doppler shifts  rather than tied to a fixed wavelength.
Second, to further accommodate Doppler shifts and slight variations in the position of polarization peaks and dips, each extremum is identified within a narrow spectral window around its expected position.
The 13 selected features to be injected are:
\begin{itemize}
  \item the total linear polarization $P_L=\sqrt{Q^2+U^2}$ and its normalized components $Q/P_L$ and $U/P_L$ at $\lambda_0$: 3 features;
  \item $Q/I$ on each side of the line center at its two inner minima
  with $|\lambda-\lambda_0|\in[0.05,0.2]\,{\AA}$
    and at its two wing-lobes maxima
    with $|\lambda-\lambda_0|\in[0.25,0.5]\,{\AA}$:
    4 features;
  \item $U/I$ on each side of the line center at its maximum absolute amplitude
  in the inner range 
  $|\lambda-\lambda_0|\in[0.05,0.2]\,{\AA}$
   and in the wing range
   $|\lambda-\lambda_0|\in[0.25,0.5]\,{\AA}$:
   4 features;
  \item $V/I$ on each side of the line center at its largest absolute value with
  $|\lambda-\lambda_0|\in[0,1]\,{\AA}$:
  2 features.
\end{itemize}
Figure~\ref{fig:profiles} shows the selected spectral features for a representative sample, while
their impact on network performance is studied in Sect.~\ref{sec:baseline}. 

\subsection{Architecture and loss}
\label{sec:arch}

As shown in the fourth panel of Fig.~\ref{fig:pipeline}, the neural network is composed of three main components: a convolutional encoder, a shared trunk of fully connected layers, which also receives the injected features, and two output heads.
The encoder is a 1D convolutional network applied to the normalized spectrum $\bm{S}$. It consists of four blocks, each applying, in order, a convolution (kernel size 3), batch normalization, ReLU activation, max-pooling
by a factor of 2, and dropout (rate 0.05), with 24, 48, 96, and 192 channels, respectively.
A global average pooling then yields a vector
of $192$ components,
which is concatenated with the
$13$ normalized injected features $\bm{\phi}(\bm{S})$ and fed to a trunk of two fully connected layers of $128$ units with ReLU activation and
dropout (rate $0.2$). 
The trunk output feeds two linear heads, which predict the mean $\hat{y}_j$ and the log-variance $\log\sigma_j^2$ ($j=1,\dots,D$)
for each of the $D$ target components.
Here $D=18$ ($D=36$ when including bulk velocities). The log-variance is clamped to $[-10,10]$ for numerical stability.

The network therefore predicts a Gaussian distribution
with diagonal covariance for the normalized target $\bm{y}$, namely
\begin{equation*}
p(\bm{y}\,|\,\bm{S})=\prod_{j=1}^{D}\mathcal{N}\bigl(y_j;\,\hat{y}_j(\bm{S}),\,\sigma_j^2(\bm{S})\bigr),
\end{equation*}
where $\mathcal{N}$ denotes the Gaussian density with mean $\hat{y}$ and variance $\sigma^2$.
The network
is trained by minimizing the Gaussian negative log-likelihood (NLL) on the training set of $N$ samples $(\bm{S}^{(i)},\bm{y}^{(i)})$, with $i=1,\ldots,N$, 
\begin{equation}
  \mathcal{L}=\frac{1}{2DN}\sum_{i=1}^{N}\sum_{j=1}^{D}\left[
  \frac{\bigl(y_j^{(i)}-\hat{y}_j(\bm{S}^{(i)})\bigr)^2}{\sigma_j^2(\bm{S}^{(i)})}
  +\log\sigma_j^2(\bm{S}^{(i)})\right].
  \label{eq:loss}
\end{equation}
The first term in Eq.~\eqref{eq:loss} penalizes discrepancies in the mean, weighted
by the predicted precision, while the second term prevents the network from reducing the loss by predicting a large variance everywhere.
The covariance is assumed diagonal, that is, the errors on different components are treated as
independent.
We train the network using the Adam optimizer with a learning rate of $10^{-3}$, a weight decay of $10^{-4}$, and a batch size of $32$. 
We stop the training if the NLL on the validation set does not improve for $30$ consecutive epochs. 
Repeating the training with different random seeds (affecting weight initialization, sample shuffling, and dropout) yields negligible variability in the inferred magnetic field components.
Moreover, a network with about three times more parameters (doubled convolutional channels) gave essentially the same results: the inversion accuracy is not limited by the network size.

\section{Results}
\label{sec:results}

Unless stated otherwise, the networks of this section are trained on $10\,000$ samples, validated on $1000$ samples and tested on $2000$ samples, for a total of 13\,000 samples per dataset. Experiments with larger training datasets show saturation above $10\,000$ samples.
In the main dataset of this work, we consider the maximum absolute magnitudes $B_{\max}=15$~G and $\varv_{\max}=0$, thus
isolating the inversion of the
magnetic field.
All considered LOSs have the same azimuth $\chi=\pi/16$.

In Sect.~\ref{sec:resources}, we describe the computational resources employed and the corresponding performance. 
In Sect.~\ref{sec:baseline}, we present the baseline inversion and the impact of the injected features.
We then study the impact of varying the spectral noise in Sect.~\ref{sec:e7}, the effect of increasing $B_{\max}$ and sign ambiguities in Sect.~\ref{sec:e4}, and the impact of scattering models in Sect.~\ref{sec:e9}. 
In Sect.~\ref{sec:e8}, we report results regarding the additional inversion of the bulk velocity field (which is zero otherwise).

The inversion quality is measured on the test set by the root-mean-square error (RMSE) of each inferred magnetic field component in each zone, compared against the RMSE of the guess-the-mean (zero) predictor, which equals the prior standard deviation, $B_{\max}/3$.
Consequently, in zones where the RMSE is close to that of the prior-mean predictor, the network extracts no information, whereas an RMSE close to zero indicates a nearly perfect inference.

\subsection{Computational resources}
\label{sec:resources}

The dataset is generated running the TRIP code on the MareNostrum 5 GPP (General Purpose Partition) supercomputer.\footnote{\url{https://www.bsc.es/marenostrum/marenostrum-5}}
Each sample requires an independent RT solution, including scattering polarization and (angle-dependent) PRD effects, which takes about 25~s on 64 cores (one core per height point).
Since the samples are independent, they are computed in parallel as separate jobs, as schematized in the second panel of Fig.~\ref{fig:pipeline}.
With 100 parallel jobs (i.e., 6400 cores in total) a dataset of 10\,000 samples is obtained in about 40~min. The time taken by dataset generation is limited only by the number of available cores.
We note that for each sample, a single RT solution yields the Stokes profiles for all 64 directions, and the single LOS $\bm{\Omega}=(\theta,\chi)$ used to train a given network is selected afterwards.
Neural network training is performed locally on a NVIDIA GeForce RTX 5060 Laptop GPU, taking between 5 and 20 minutes per model and spanning 90 to 260 epochs, depending on the noise level and LOS.

\subsection{Baseline inversion and impact of injected features}
\label{sec:baseline}

\begin{figure*}[t]
  \centering
  \includegraphics[width=\textwidth]{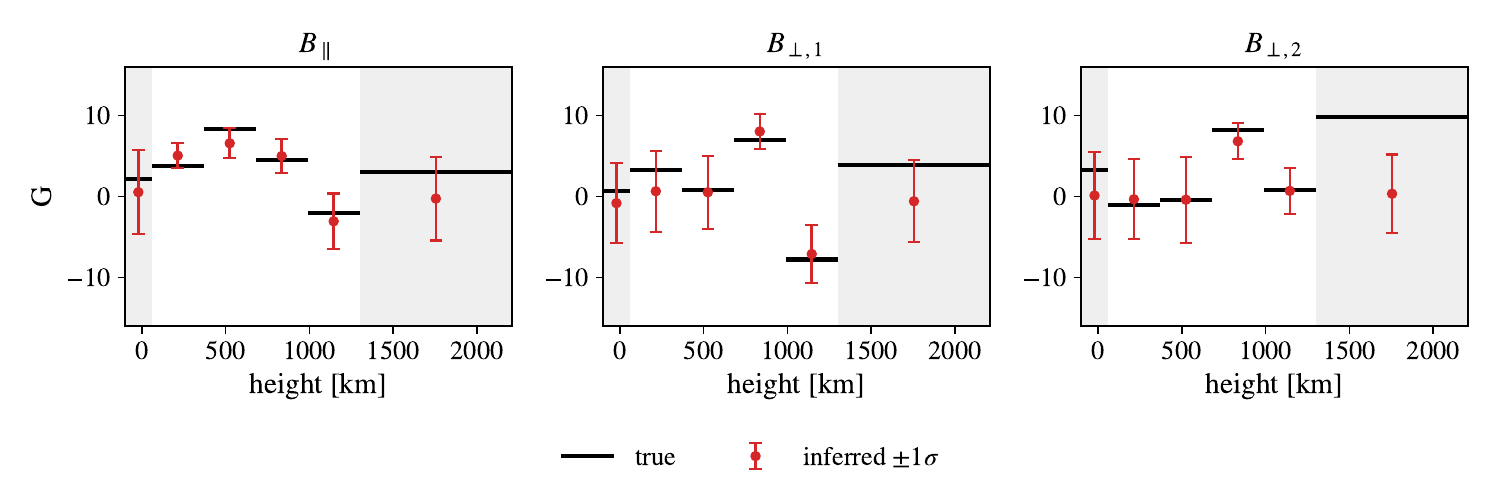}
  \caption{
  The baseline network output compared with the true solution for a representative sample of the test set: the mean ${\hat{y}}$  (red dots) and standard deviation ${\sigma}$ (red error bars) of the predicted Gaussian distribution
  for each magnetic field component $B_\parallel$, $B_{\perp,1}$, and $B_{\perp,2}$ in each of the zones for a LOS with $\mu=0.67$.
  The black lines represent the true magnetic field values while the shaded regions indicate the two control zones.}
  \label{fig:inferred}
\end{figure*}

As a baseline, we consider a separate network for each of the four LOSs considered in this work, with $\mu\in\{0.07,\,0.33,\,0.67,\,0.93\}$.
For the Gaussian white noise, we adopt a standard deviation of $\delta = 0.015\%$, which is a typical value for spectropolarimetric observations obtained with the Zurich Imaging Polarimeter \citep[ZIMPOL,][]{ramelli2010zimpol}.
As an example of the output for the LOS $\mu=0.67$, Fig.~\ref{fig:inferred} shows for a single sample the field inferred by the network together with the predicted standard deviation, compared with the true solution. 
We note that in the intermediate zones, where the line forms, the network recovers one or more magnetic field components: the inferred value is close to the true one and the predicted standard deviation is small. 
By contrast, in the zones for which the profiles carry little information about one or more components, it returns a value close to the mean of the prior ($0$~G) with a standard deviation close to that of the prior ($5$~G).
This is the case for all components in the control zones, and for the transverse components in some of the intermediate zones.

\begin{figure*}[t]
  \centering
  \includegraphics[width=\textwidth]{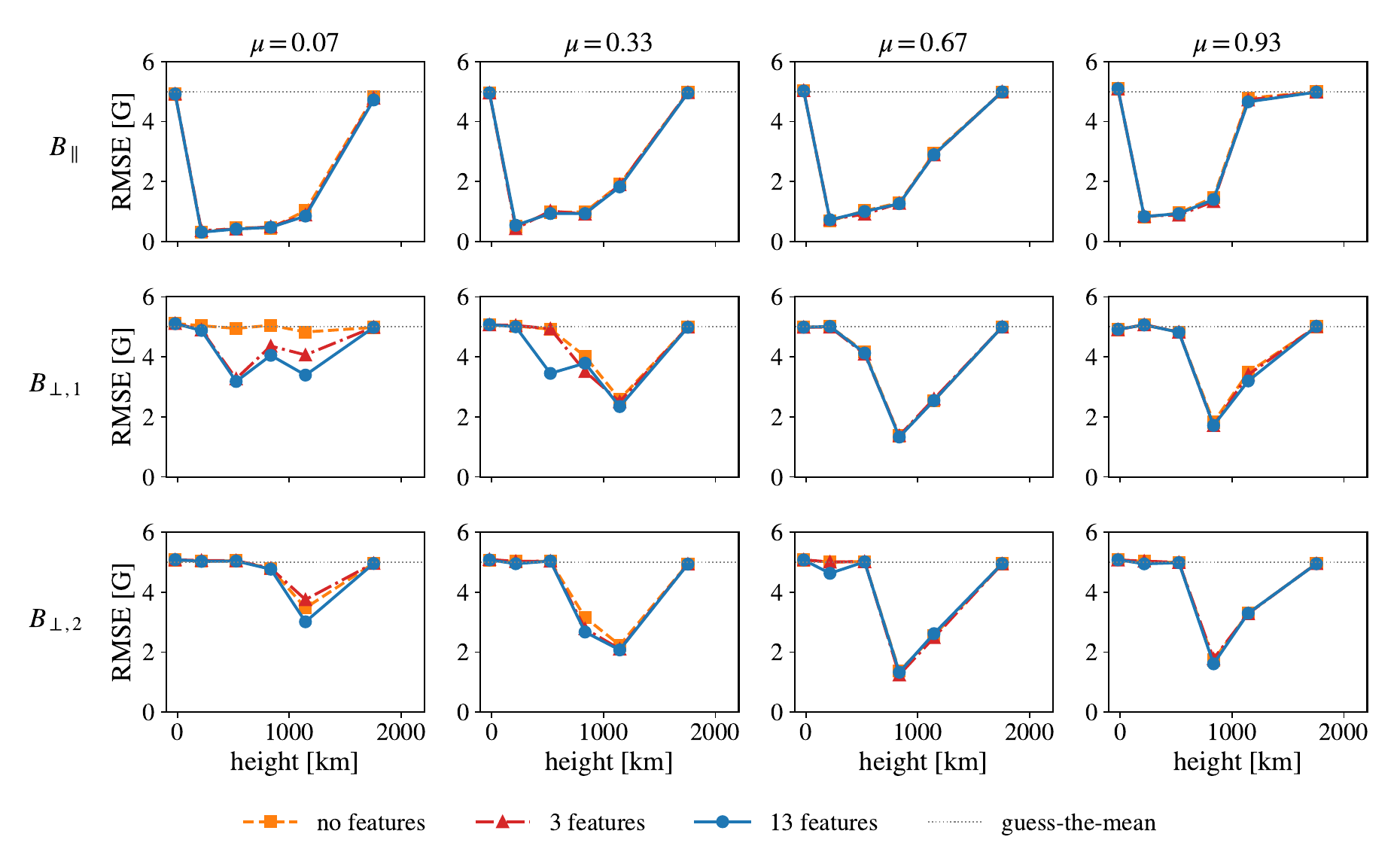}
  \caption{
  RMSE on the test set in each zone
  for each inferred magnetic field component $B_\parallel$, $B_{\perp,1}$, and $B_{\perp,2}$ (different rows) 
  and for the four considered LOSs (different columns).
  Results are shown for networks trained and tested on noisy profiles with $\delta=0.015\%$, and exploiting no injected features (orange dashed), only $3$ features (red dash-dotted), and the baseline $13$ features (blue solid).
  The horizontal dotted line is the RMSE of the guess-the-mean predictor, $B_{\max}/3=5$~G.}
  \label{fig:impact_features}
\end{figure*}

To assess the inference accuracy on the whole test set, Fig.~\ref{fig:impact_features} shows the RMSE of each magnetic field component in each zone for the four considered LOSs. The baseline output, shown as the solid blue line, is compared with that of a network using only three injected features ($Q/I$ and $U/I$ at $\lambda_0$ and the largest $V/I$ peak), and with that of a network without injected features.
In the baseline, the longitudinal component $B_\parallel$ is robustly recovered with an RMSE between $0.3$ and $1.4$~G in the zones between $60$ and $990$~km for all LOSs.
The sensitivity of Ca~{\sc i}~4227 to $B_\parallel$ arises from magneto-optical, Zeeman, and Hanle effects.
These mechanisms operate, in this order, from the wings to the core of the line, and thus bring information about magnetic fields at increasing heights \citep[e.g.,][]{janett2026}.
The poor inference at $\mu=0.93$ in the zone between $990$ and $1300$~km can be understood by noticing that at these heights the sensitivity to $B_\parallel$ is due to the Hanle effect that, however, loses efficacy when the magnetic field approaches the vertical.
The retrieval of $B_\parallel$ is essentially unaffected by the injection of features.

The transverse components $\bm{B}_\perp=\bigl(B_{\perp,1},\,B_{\perp,2}\bigr)$ are recovered mainly in the upper zones between $680$ and $1300$~km, where the line core forms, with an accuracy that depends on the LOS.
In fact, for the considered field strengths, information on $\bm{B}_\perp$ comes mainly from the Hanle effect, which operates only in the line core.
Between $370$ and $680$~km, $B_{\perp,1}$ is also partially recovered for $\mu=0.07$ and $\mu=0.33$ (RMSE $3.2$--$3.5$~G), while the error on $B_{\perp,2}$ remains close to that of the guess-the-mean predictor.

The injected features affect the retrieval of $\bm{B}_\perp$ only for some directions and zones.
The largest effect is found for $B_{\perp,1}$ for limb LOSs ($\mu=0.07$ and $\mu=0.33$) close to the 500~km height.
In most cases, the convolutional encoder is therefore able to extract the information on the magnetic field directly from the input spectra.
The sensitivity of the input features to the magnetic field in each zone also provides network explainability and is further detailed in Appendix~\ref{app:featmaps}.
As expected, no magnetic field component is recovered in the two control zones (lowest and highest), for any LOS.

\begin{figure}[t]
  \centering
  \includegraphics[width=\columnwidth]{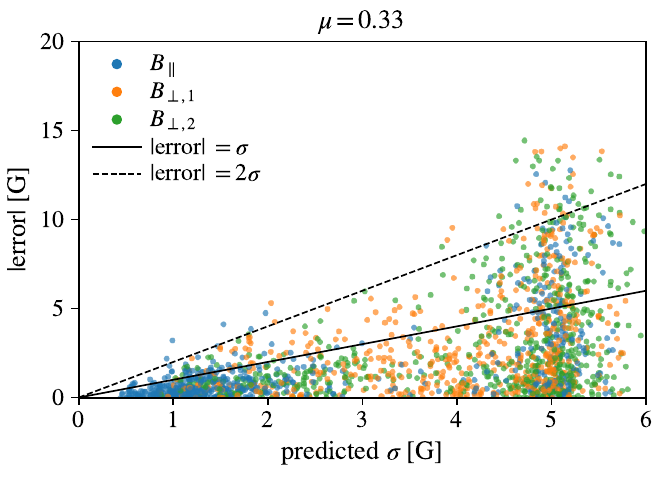}
  \caption{Absolute error of the predicted means ($\mathrm{error}=\hat{y}_j-y_j$ for the $j$th target) as a function of the predicted standard deviation $\sigma_j$ for $\mu=0.33$ (other LOSs behave similarly).
  Each point corresponds to one zone and field component of the first $100$ samples of the test set.
  The solid and dashed lines correspond to an error equal to $\sigma$ and $2\sigma$, respectively.
  The few points with $\sigma>6$~G (less than $1\%$) are not shown.}
  \label{fig:noise_sigma}
\end{figure}

Figure~\ref{fig:noise_sigma} compares the absolute error of the predicted means with the predicted $\sigma$ (which quantifies the uncertainty of the inference).
For a well-calibrated Gaussian uncertainty, the error is smaller than $\sigma$ in $68\%$ of the cases and smaller than $2\sigma$ in $95\%$ of them.
Over the whole test set, these two fractions are $73$--$76\%$ and $95$--$97\%$ for the four LOSs.
The predicted $\sigma$ is therefore a good, and on average slightly conservative, indicator of the uncertainty of each inferred magnetic component.
The accumulation of points at $\sigma\approx5$~G, the standard deviation of the prior, corresponds to components on which the profiles carry little or no information, while larger values of $\sigma$ are related to the $180^\circ$ ambiguity (see Sect.~\ref{sec:e4}).

\subsection{Impact of photon noise}
\label{sec:e7}

\begin{figure*}[t]
  \centering
  \includegraphics[width=\textwidth]{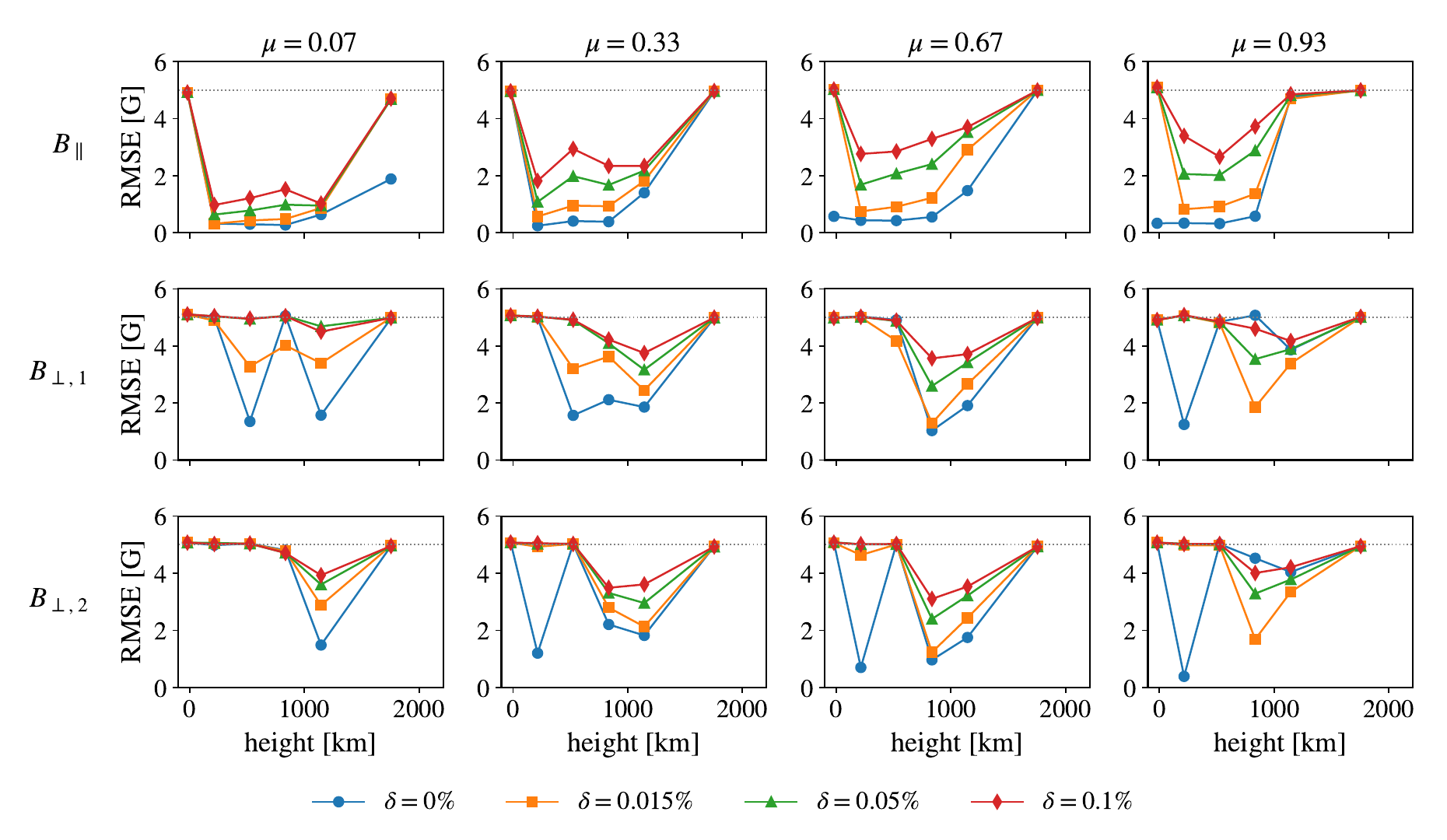}
  \caption{
  RMSE on the test set in each zone
  for each inferred magnetic field component $B_\parallel$, $B_{\perp,1}$, and $B_{\perp,2}$ (different rows) 
  and for the four considered LOSs (different columns).
  Results are shown for networks trained and tested
  with the baseline 13 injected features and
  with varying noise levels $\delta \in \{0\%, 0.015\%, 0.05\%, 0.1\% \}$ (different line colors).
  The horizontal dotted line indicates the RMSE of the guess-the-mean predictor $B_{\max}/3=5$~G.}
  \label{fig:impact_noise}
\end{figure*}

We analyze how the inference accuracy changes
when photon noise is removed or further increased in synthetic Stokes profiles.
Figure~\ref{fig:impact_noise} shows that in the noise-free case (i.e., $\delta=0\%$), an additional sensitivity to all magnetic field components
appears, mostly in the lower zones.
In particular, the transverse components in $\bm{B}_\perp$
are also recovered below $680$~km.
Similarly, $B_\parallel$ is recovered in the lowest zone at $\mu=0.67$ and $\mu=0.93$, and in the highest zone at $\mu=0.07$.
These sensitivities are related to very small, hardly detectable features (e.g., $U/I<0.005$\%), and arise from 
magneto-optical effects,\footnote{This was proved zeroing the anomalous dispersion coefficient $\rho_V=0$ in the propagation matrix $K$, cf. Eq.~\eqref{eq:RT}.} even for $\bm{B}_\perp$ \citep[see][]{alsina2018CaI}.
As soon as a modest amount of noise is introduced, most of these sensitivities vanish, so they cannot be exploited in practice.

In contrast,
the magnetic field components recovered in higher zones
are considerably more robust, as they persist at moderate
noise levels and degrade gradually as the noise level further increases.
We also note that in a few cases (e.g., $\bm{B}_\perp$ between $680$ and $990$~km at $\mu=0.93$) the noise-free network is less accurate than the one trained with $\delta=0.015\%$, which suggests that noise can act as regularization.

\subsection{Impact of magnetic field magnitude and sign ambiguities}
\label{sec:e4}

\begin{figure*}[t]
  \centering
  \includegraphics[width=\textwidth]{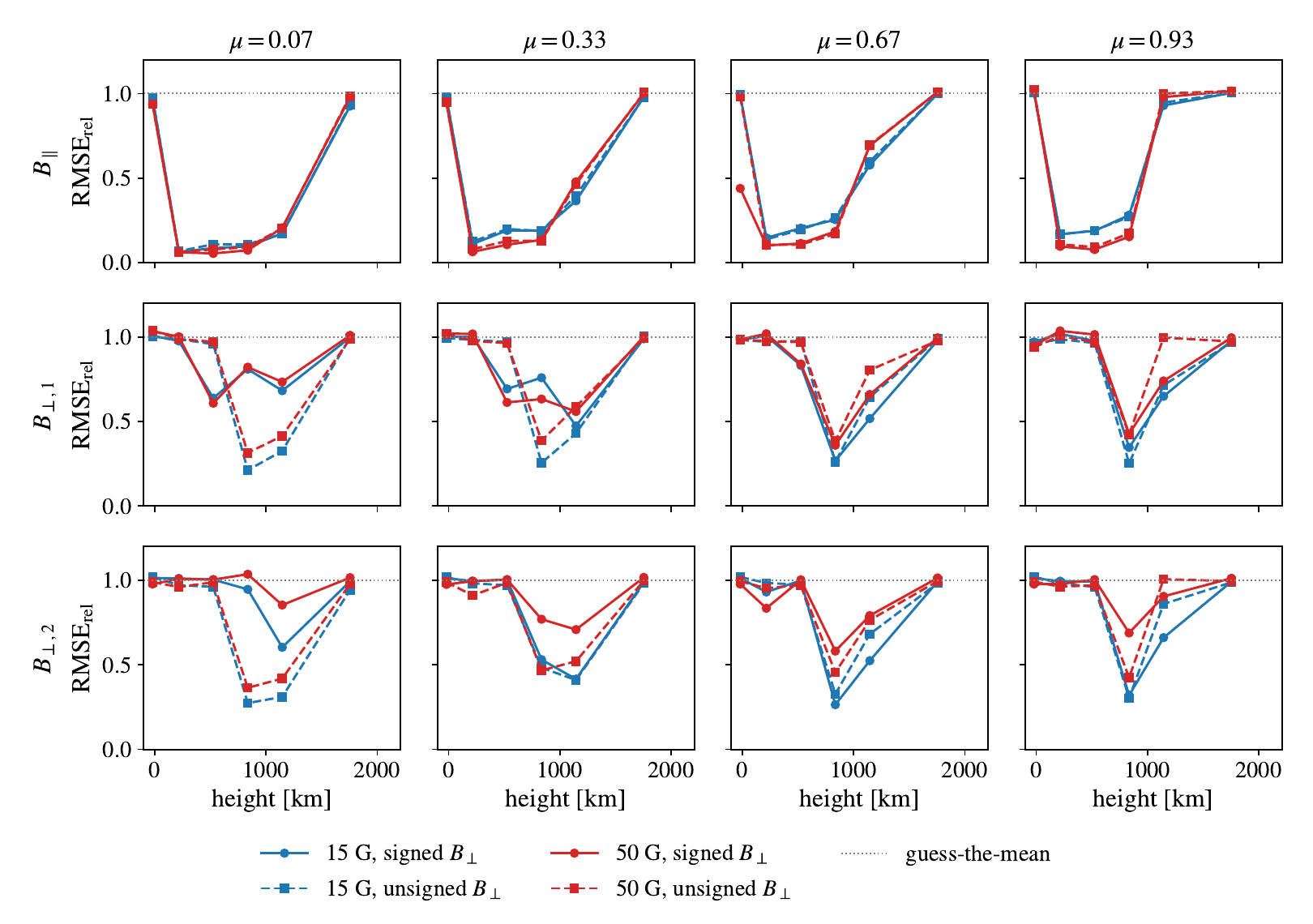}
  \caption{
Relative RMSE on the test set in each zone
  for each inferred magnetic field component $B_\parallel$, $B_{\perp,1}$, and $B_{\perp,2}$ (different rows) 
  and for the four considered LOSs (different columns) for $B_{\max}=15$~G (blue lines) and $B_{\max}=50$~G (red lines).
  Results are shown for networks trained and tested on noisy profiles with $\delta=0.015\%$ and with the baseline 13 injected features,
  targeting the signed 
  $B_{\perp,1}$ and $B_{\perp,2}$ (solid lines)
  and the unsigned $|B_{\perp,1}|$ and $|B_{\perp,2}|$ (dashed lines) 
  transverse components, respectively. To facilitate training for $\mu=0.07$ and $\mu=0.93$ with $B_{\max}=50$~G, and signed $\bm{B}_{\perp}$, we use the trained baseline network as a warm start.}  
  \label{fig:bmax}
\end{figure*}

To assess the ability of the network to infer the magnetic field in different scenarios, we also considered a dataset generated with $B_{\max}=50$~G.
Since the prior standard deviation for each component is $B_{\max}/3$, in Fig.~\ref{fig:bmax} we display the relative RMSE (RMSE$_\mathrm{rel}$), defined as the ratio between the RMSE and the standard deviation of the corresponding target, so that the guess-the-mean predictor gives RMSE$_\mathrm{rel}=1$ and the different cases can be compared. We observe that the longitudinal component $B_\parallel$ is generally better recovered than in the $B_{\max}=15$~G case,
likely because of the larger Zeeman-induced $V/I$ signals.

\begin{figure}[t]
  \centering
  \includegraphics[width=\columnwidth]{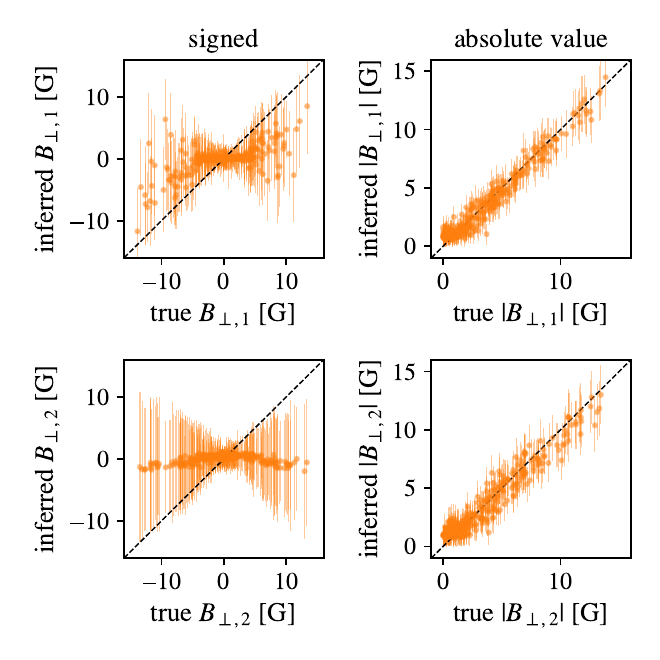}
  \caption{
  Scatter plot of the inferred against the true values of the transverse magnetic field components $B_{\perp,1}$ (top row) and $B_{\perp,2}$ (bottom row) at $\mu=0.07$ in the zone $680$--$990$~km for $300$ test samples.
  Results are shown for networks trained and tested on noisy profiles with $\delta=0.015\%$ and with the baseline 13 injected features,
  targeting the signed 
  $B_{\perp,1}$ and $B_{\perp,2}$ (left column)
  and the unsigned $|B_{\perp,1}|$ and $|B_{\perp,2}|$ (right column) 
  The error bars indicate the predicted standard deviation, while the dashed line represents the identity.}
  \label{fig:abs_scatter}
\end{figure}

The transverse components in $\bm{B}_\perp$ are recovered less accurately for $50$~G, i.e., for field strengths larger than the Hanle critical field (25\,G for Ca~{\sc i} 4227). To improve inference, for $\mu=0.07$ and $\mu=0.93$, we initialized the network with the weights of the baseline case before training.
The difficulty of retrieving signed transverse components close to the limb and to the disk center is possibly related to the $180^\circ$ Hanle ambiguity: in certain geometries\footnote{When the pumping radiation field has cylindrical symmetry around the vertical (as in a 1D setting), a $180^\circ$ ambiguity for the Hanle effect is found in the radiation scattered at $\mu=0$ and $\mu=1$.} the transverse fields $\bm{B}_{\perp}$ and $-\bm{B}_{\perp}$ produce, via the Hanle effect, identical Stokes $Q$ and $U$ signals, 
resulting in errors in the inference of the (signed) values of $B_{\perp,1}$ and $B_{\perp,2}$ \citep[e.g.,][]{AsensioRamos2008}.
To analyze the impact of such ambiguity, for the same datasets with $B_{\max}=15$~G and $B_{\max}=50$~G, we additionally train the network with the unsigned targets $|B_{\perp,1}|$ and $|B_{\perp,2}|$, rather than the signed components.
Figure~\ref{fig:bmax} shows that in this case a substantial magnetic sensitivity to $\bm{B}_\perp$ is recovered around 1000~km for all LOSs and both values of $B_{\max}$.
This indicates that a substantial part of the Hanle sensitivity to the transverse components is not captured by the baseline network because of a sign ambiguity.
Fig.~\ref{fig:abs_scatter} shows some representative scatter plots of the inferred against the true transverse magnetic field for 300 samples of the test set, comparing the results between the networks trained on the signed and unsigned components. The bow-tie shape of the error bars in the signed case indicates that the network identifies the absolute value of the transverse field but not its sign. This bow-tie shape disappears when considering the unsigned components.
The sign-ambiguity problem is further detailed in Appendix~\ref{app:scatter}.

\subsection{Impact of scattering description}
\label{sec:e9}

The dataset used in the previous sections was generated including PRD effects in the general angle-dependent form. This very accurate model of scattering processes is particularly important for Ca~{\sc i}~4227 \citep[e.g.,][]{janett2021a}.
To study the role of the scattering description, we train the same network on datasets generated by considering either the angle-averaged approximation \citep[PRD-AA; e.g.,][]{rees1982} or the limit of CRD. %

\begin{figure}[t]
  \centering
  \includegraphics[width=\columnwidth]{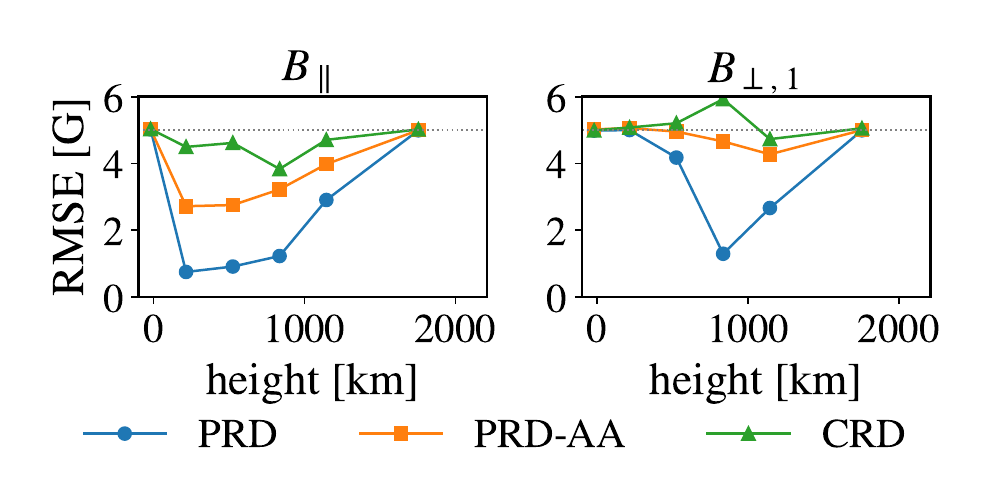}
  \caption{
  RMSE on the PRD test set in each zone for the inferred magnetic field components $B_\parallel$ (left panel) and $B_{\perp,1}$ (right panel) for the LOS $\mu=0.67$.
  Results are shown for networks trained on noisy profiles with $\delta=0.015\%$ and with the baseline 13 injected features, using the PRD, PRD-AA, and CRD descriptions of scattering processes (different line colors).
  The component $B_{\perp,2}$ is not shown, as it behaves similarly to $B_{\perp,1}$. 
  }
  \label{fig:impact_kernel}
\end{figure}

\begin{figure}[t]
  \centering
  \includegraphics[width=\columnwidth]{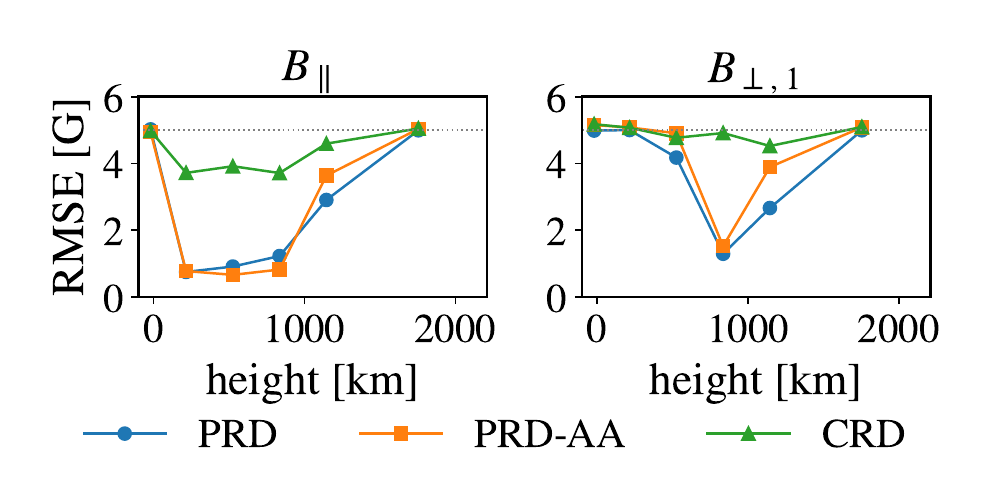}
  \caption{
  Same as Fig.~\ref{fig:impact_kernel}, but with the same scattering description (PRD, PRD-AA, or CRD) used for both training and testing.
  }
  \label{fig:impact_kernel_v2}
\end{figure}

We first tested the PRD-AA and CRD inferences against the most general PRD test set. Figure~\ref{fig:impact_kernel} shows a representative example of the RMSE per zone for the three scattering descriptions. The results indicate that the simplified scattering models are not suitable for reliably recovering the magnetic field from profiles generated with angle-dependent PRD,
especially its transverse component.
We further investigate the role of the scattering model by testing each network on a test set generated using the same model as during training. Interestingly, Fig.~\ref{fig:impact_kernel_v2} shows that
the PRD-AA results almost coincide with angle-dependent ones, while the CRD inference is inaccurate.
This is likely due to the reduced spectral content of the CRD profiles, which lack the PRD wing lobes and near-wing minima that are sensitive to the magnetic field at lower heights.
These results provide evidence that accounting for %
PRD is crucial for the reliable recovery of the magnetic field through the Ca~{\sc i}~4227 polarization signal.

\subsection{Impact of velocities}
\label{sec:e8}
In this section, we analyze the effect of including bulk velocities in the inversion pipeline, adding a velocity field in both the atmospheric models and in the targets. 
We recall that velocity gradients produce asymmetries in the polarization profiles \citep[e.g.,][]{guerreiro2024} and that
the LOS velocity also impacts the emergent intensity, which is also part of the network input.
We use the same data generation process for the velocity field as for $\bm{B}$ (see Sect~\ref{sec:data}), setting the maximum velocity magnitude to $\varv_{\max}=7$~km/s and doubling the output heads (from 18 to 36).
Due to the increased network output, we enrich the training set up to 17\,000 samples, which is adequate because the resulting RMSE saturates already for a set of 14\,000 samples. 

\begin{figure*}
  \centering
  \includegraphics[width=\textwidth]{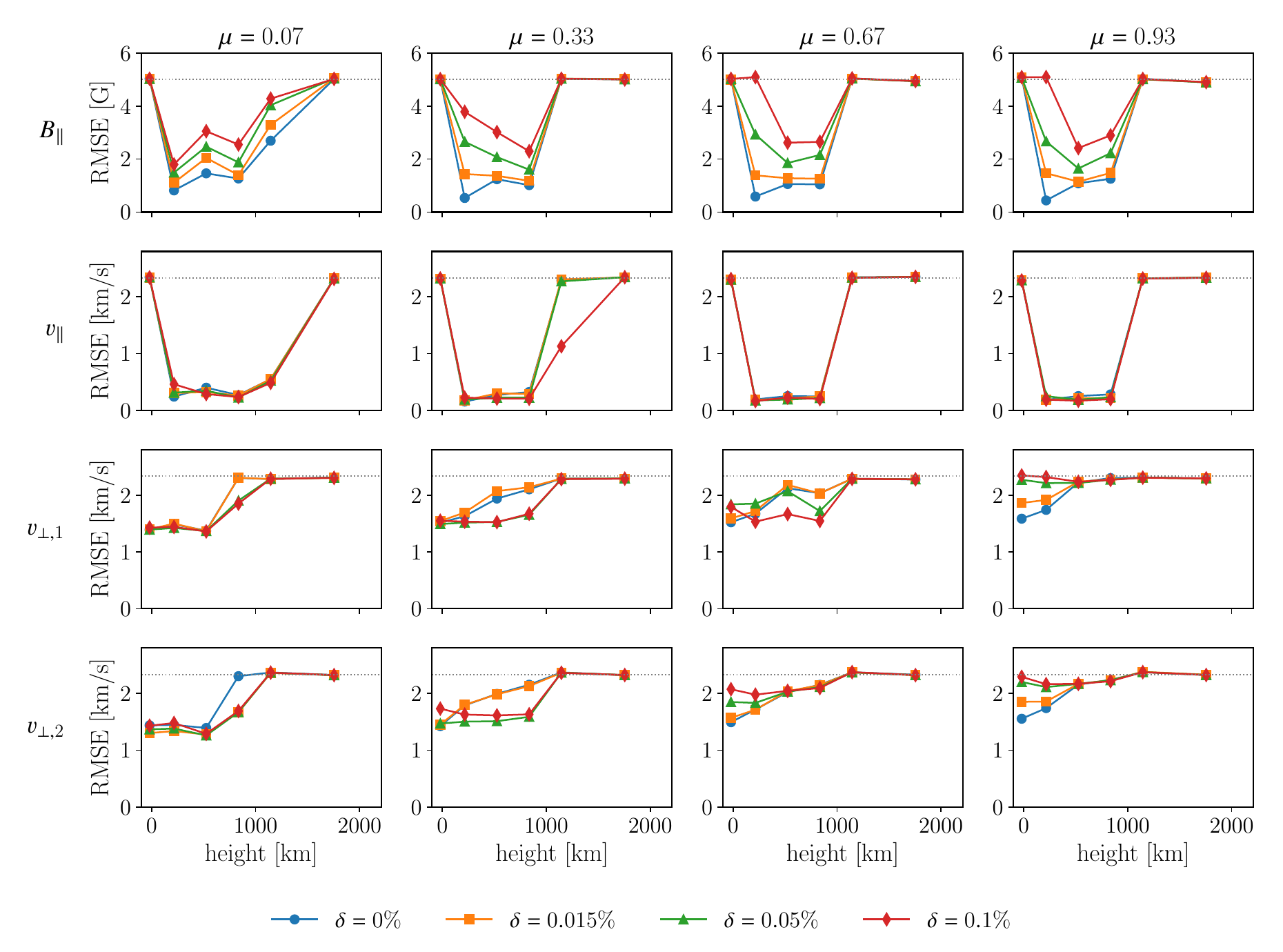}
  
  \caption{
  RMSE on the test set in each zone
  for the inferred magnetic field component $B_\parallel$
  and each bulk velocity field component $\varv_\parallel$, $\varv_{\perp,1}$, and $\varv_{\perp,2}$
  (different rows) and for the four considered LOSs (different columns).
  Results are shown for networks trained and tested
  with the baseline 13 injected features and
  with varying noise levels $\delta \in \{0\%, 0.015\%, 0.05\%, 0.1\% \}$ (different line colors).
  The horizontal dotted lines indicate the RMSE of the guess-the-mean predictor $B_{\max}/3=5$~G and $\varv_{\max}/3=2.33$~km/s.
  The results for the transverse magnetic field components are omitted, as their diagnostic sensitivity is lost.}
  \label{fig:impact_noise_velocity}
\end{figure*}

\begin{figure*}
  \centering
  \includegraphics[width=0.9\textwidth]{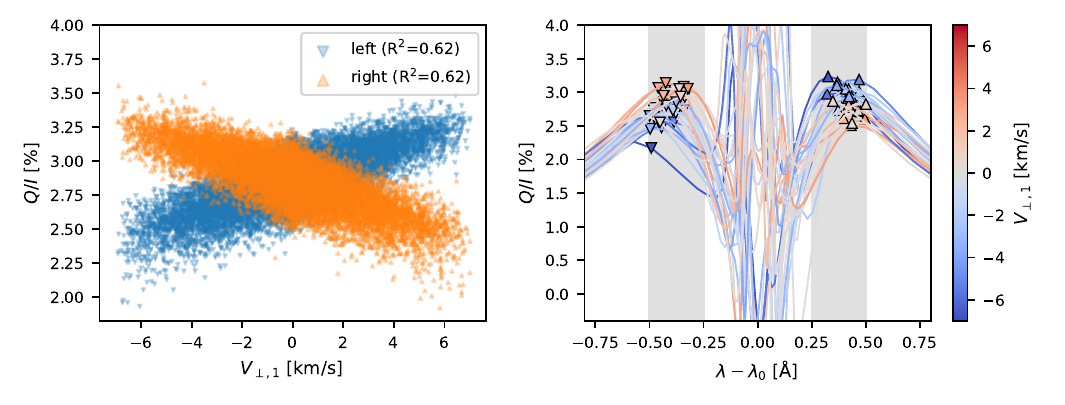}
  \vspace*{-0.1cm}
  \caption{Sensitivity of the $Q/I$ wing lobes to the transverse component of the bulk velocity $\varv_{\perp,1}$ in the lowest zone (from $-100$ to $60$~km), for $\mu=0.07$.
  Left: scatter plot over the training set of the left and right wing-lobes maxima versus $\varv_{\perp,1}$, with the squared correlation coefficient $R^2$.
  Right: $30$ randomly selected $Q/I$ profiles colored by $\varv_{\perp,1}$, with the two wing-lobes features marked on each profile and the shaded wavelength ranges where they are searched. A similar behavior is observed for $U/I$ and $\varv_{\perp,2}$.}
  \label{fig:asimmetries}
\end{figure*}

Figure~\ref{fig:impact_noise_velocity} shows that including bulk velocities has an effect on the retrieval of $B_\parallel$ analogous to that of adding noise.
Meanwhile, the sensitivity to $\bm{B}_\perp$ is completely lost (and thus not shown).
The longitudinal component $\varv_\parallel$ is robustly recovered by the network with an RMSE below $0.5$~km/s in the zones between $60$ and $990$~km for all directions.
The transverse components $\varv_{\perp,1}$ and $\varv_{\perp,2}$ are weakly recovered in the lower zones between $-100$ and $680$~km, with an RMSE between $1.3$ and $2.0$~km/s. 
Interestingly, this sensitivity is larger for $\mu\approx0$, where it is also very robust to noise, and is encoded in the asymmetries in the linear polarization lobes (which have large magnitude close to the limb) as shown in Fig.~\ref{fig:asimmetries}.
The exact mechanism driving this wing lobes sensitivity to transverse velocities in deep layers stays unclear and is left for a future investigation.

\section{Conclusions}
\label{sec:conclusions}
In this work, we presented what is, to our knowledge, the first supervised neural network pipeline for inverting spectropolarimetric signals including scattering polarization.
We tested the network on synthetic data for the Ca~{\sc i} 4227\,{\AA} line, computed in a 1D plane-parallel framework accounting for Zeeman, Hanle, and PRD effects.
We trained the network on a synthetic dataset of 10\,000 pairs, each mapping a randomly generated magnetic field configuration to the corresponding emergent Stokes profiles.
By assuming that the thermal stratification of the atmosphere is given, the neural network effectively maps the emergent Stokes profiles to the stratified vector of the magnetic field, which is returned as a Gaussian predictive distribution whose standard deviation quantifies the associated uncertainty.
To improve inference accuracy and network explainability, physically motivated features extracted from the Stokes profiles bypass the convolutional encoder and are injected directly into the fully connected trunk of the network.
Crucially, the method is fast to train (ranging from 5 to 20 minutes on a laptop GPU) and, above all, at inference, which takes less than a millisecond per input spectrum.
The most expensive step is dataset generation (about $40$ minutes for $10\,000$ samples on $6400$ cores),  although it is highly parallelizable.

The predicted standard deviation is a key output of the method, as it indicates the height ranges to which the emergent Stokes profiles are sensitive. Moreover,
the predicted standard deviation closely tracks the actual error,
approaching the prior standard deviation in height ranges where the input spectrum carries little or no information,
and is thus a good indicator of the uncertainty of the inferred magnetic component in a zone.

The longitudinal components of the magnetic field are well recovered by the network
in the zones between $60$ and $990$~km.
The network also shows sensitivity to the transverse components of the magnetic field around 1000~km, which can be attributed to the Hanle effect.
At higher field strengths ($B_{\max}=50$~G, i.e. twice the Hanle critical field of Ca~{\sc i}~4227), this sensitivity is reduced and training becomes more difficult for $\mu\approx 1$, where polarization signals are also smaller.
We also noticed that sign ambiguities affect the recovery of $\bm B_\perp$: the network with unsigned targets improves the inference of the transverse magnetic field for all LOSs and for both field strengths.
Crucially, the magnetic sensitivities persist in the presence of photon noise at the level typical of current observations ($\delta=0.015\%$).
Our analysis additionally uncovered magnetic sensitivity in the deepest zones due to magneto-optical effects. However, this sensitivity is largely lost when photon noise is included, so it is of theoretical interest but of little practical use.

Additional numerical results, obtained with the PRD-AA approximation and in the CRD limit, show that an accurate treatment of PRD is crucial to reliably recover the magnetic field stratification from the Ca~{\sc i}~4227 polarization signal.
We also found that including bulk velocities in the retrieval degrades the recovery of the longitudinal component of the magnetic field in a way similar to adding noise, while completely suppressing the sensitivity to its transverse components.
The longitudinal component of the bulk velocity field is well recovered in the zones between $60$ and $990$~km,
whereas its transverse components are only weakly recovered  between $-100$ and $680$~km.

The main limitation of this approach is the computational effort required to generate a large dataset accounting for angle-dependent PRD effects:
It remains unclear whether this approach can be extended to also retrieve the thermal stratification of the atmosphere (currently assumed to be known a priori), and whether it can be generalized beyond the 1D plane-parallel case.
As future work, we foresee the use of generative models \citep[e.g., diffusion or normalizing flows, as in][]{diaz2022bayesian} to describe the posterior distribution beyond the Gaussian approximation adopted here. Such models can represent multimodal posteriors, such as those induced by sign ambiguities, as well as spatial correlations among the inferred components across zones.

\section*{Acknowledgements}
This work was financed by the Swiss National Science Foundation (SNSF) through grants 200021-231308 and CRSK-2\_235805.
IRSOL is supported by the Swiss Confederation (SEFRI), Canton Ticino, the city of Locarno, and the local municipalities. The authors thankfully acknowledge the resources provided by the Barcelona Supercomputing Center in Mare Nostrum 5 GPP through project EHPC-REG-2025R02-308.

\bibliographystyle{abbrvnat}
\bibliography{references}

\begin{thebibliography}{34}
\providecommand{\natexlab}[1]{#1}
\providecommand{\url}[1]{\texttt{#1}}
\expandafter\ifx\csname urlstyle\endcsname\relax
  \providecommand{\doi}[1]{doi: #1}\else
  \providecommand{\doi}{doi: \begingroup \urlstyle{rm}\Url}\fi

\bibitem[{Alsina Ballester} et~al.(2018){Alsina Ballester}, {Belluzzi}, and
  {Trujillo Bueno}]{alsina2018CaI}
E.~{Alsina Ballester}, L.~{Belluzzi}, and J.~{Trujillo Bueno}.
\newblock {Magneto-optical Effects in the Scattering Polarization Wings of the
  Ca I 4227 {\r{A}} Resonance Line}.
\newblock \emph{ApJ}, 854\penalty0 (2):\penalty0 150, Feb. 2018.
\newblock \doi{10.3847/1538-4357/aa978a}.

\bibitem[{Asensio Ramos} and {de la Cruz
  Rodr{\'i}guez}(2025)]{AsensioRamos2025}
A.~{Asensio Ramos} and J.~{de la Cruz Rodr{\'i}guez}.
\newblock Neural translation for stokes inversion and synthesis.
\newblock \emph{A\&A}, 703:\penalty0 A55, 2025.
\newblock \doi{10.1051/0004-6361/202556195}.

\bibitem[Asensio~Ramos and D{\'\i}az~Baso(2019)]{asensio2019stokes}
A.~Asensio~Ramos and C.~J. D{\'\i}az~Baso.
\newblock Stokes inversion based on convolutional neural networks.
\newblock \emph{A\&A}, 626:\penalty0 A102, 2019.

\bibitem[{Asensio Ramos} et~al.(2008){Asensio Ramos}, {Trujillo Bueno}, and
  {Landi Degl'Innocenti}]{AsensioRamos2008}
A.~{Asensio Ramos}, J.~{Trujillo Bueno}, and E.~{Landi Degl'Innocenti}.
\newblock Advanced forward modeling and inversion of stokes profiles resulting
  from the joint action of the hanle and zeeman effects.
\newblock \emph{ApJ}, 683:\penalty0 542, 2008.

\bibitem[{Asensio Ramos} et~al.(2026){Asensio Ramos}, {Yang}, {Mart{\'\i}nez
  Gonz{\'a}lez}, {Dodds}, and {Sun}]{asensio_ramos2026}
A.~{Asensio Ramos}, K.~E. {Yang}, M.~J. {Mart{\'\i}nez Gonz{\'a}lez}, S.~C.
  {Dodds}, and X.~{Sun}.
\newblock {3DStokesFlow: Simulation-based inference for 3D Stokes profiles
  using flow matching}.
\newblock \emph{\aap}, 713:\penalty0 A89, Sept. 2026.
\newblock \doi{10.1051/0004-6361/202661300}.

\bibitem[{Benedusi} et~al.(2022){Benedusi}, {Janett}, {Riva}, {Krause}, and
  {Belluzzi}]{benedusi2022}
P.~{Benedusi}, G.~{Janett}, S.~{Riva}, R.~{Krause}, and L.~{Belluzzi}.
\newblock {Numerical solutions to linear transfer problems of polarized
  radiation. III. Parallel preconditioned Krylov solver tailored for modeling
  PRD effects}.
\newblock \emph{A\&A}, 664:\penalty0 A197, Aug. 2022.
\newblock \doi{10.1051/0004-6361/202243059}.

\bibitem[{Benedusi} et~al.(2023){Benedusi}, {Riva}, {Zulian},
  {{\v{S}}t{\v{e}}p{\'a}n}, {Belluzzi}, and {Krause}]{benedusi2023}
P.~{Benedusi}, S.~{Riva}, P.~{Zulian}, J.~{{\v{S}}t{\v{e}}p{\'a}n},
  L.~{Belluzzi}, and R.~{Krause}.
\newblock {Scalable matrix-free solver for 3D transfer of polarized radiation
  in stellar atmospheres}.
\newblock \emph{Journal of Computational Physics}, 479:\penalty0 112013, Apr.
  2023.
\newblock \doi{10.1016/j.jcp.2023.112013}.

\bibitem[Benedusi et~al.(2026)Benedusi, Riva, del Pino~Alem{\'a}n, Janett,
  Riva, {\v{S}}t{\v{e}}p{\'a}n, Krause, Trujillo~Bueno, and
  Belluzzi]{benedusi20263d}
P.~Benedusi, S.~Riva, T.~del Pino~Alem{\'a}n, G.~Janett, F.~Riva,
  J.~{\v{S}}t{\v{e}}p{\'a}n, R.~Krause, J.~Trujillo~Bueno, and L.~Belluzzi.
\newblock 3d radiative transfer modeling of scattering polarization with
  partial frequency redistribution: I. verification and disk-center results for
  the solar ca i line at 4227 {\aa}.
\newblock \emph{A\&A}, 715:\penalty0 A83, 2026.

\bibitem[{Bommier}(1997{\natexlab{a}})]{bommier1997a}
V.~{Bommier}.
\newblock {Master equation theory applied to the redistribution of polarized
  radiation, in the weak radiation field limit. I. Zero magnetic field case}.
\newblock \emph{A\&A}, 328:\penalty0 706--725, Dec. 1997{\natexlab{a}}.

\bibitem[{Bommier}(1997{\natexlab{b}})]{bommier1997b}
V.~{Bommier}.
\newblock {Master equation theory applied to the redistribution of polarized
  radiation, in the weak radiation field limit. II. Arbitrary magnetic field
  case}.
\newblock \emph{A\&A}, 328:\penalty0 726--751, Dec. 1997{\natexlab{b}}.

\bibitem[Campbell et~al.(2026)Campbell, Mathioudakis, and
  Quintero~Noda]{campbell2026transformers}
R.~J. Campbell, M.~Mathioudakis, and C.~Quintero~Noda.
\newblock Transformers for stratified spectropolarimetric inversion: proof of
  concept.
\newblock \emph{ApJ}, 996\penalty0 (1):\penalty0 63, 2026.

\bibitem[{Capozzi} et~al.(2022){Capozzi}, {Alsina Ballester}, {Belluzzi}, and
  {Trujillo Bueno}]{capozzi2022}
E.~{Capozzi}, E.~{Alsina Ballester}, L.~{Belluzzi}, and J.~{Trujillo Bueno}.
\newblock {The polarization angle in the wings of Ca I 4227: A new observable
  for diagnosing unresolved photospheric magnetic fields}.
\newblock \emph{\aap}, 657:\penalty0 A44, Jan. 2022.
\newblock \doi{10.1051/0004-6361/202140753}.

\bibitem[{de la Cruz Rodr{\'\i}guez} and {van
  Noort}(2017)]{delacruz_rodriguez2017}
J.~{de la Cruz Rodr{\'\i}guez} and M.~{van Noort}.
\newblock {Radiative Diagnostics in the Solar Photosphere and Chromosphere}.
\newblock \emph{\ssr}, 210\penalty0 (1-4):\penalty0 109--143, Sept. 2017.
\newblock \doi{10.1007/s11214-016-0294-8}.

\bibitem[{del Toro Iniesta} and {Ruiz Cobo}(2016)]{del_toro2016}
J.~C. {del Toro Iniesta} and B.~{Ruiz Cobo}.
\newblock {Inversion of the radiative transfer equation for polarized light}.
\newblock \emph{Living Reviews in Solar Physics}, 13\penalty0 (1):\penalty0 4,
  Nov. 2016.
\newblock \doi{10.1007/s41116-016-0005-2}.

\bibitem[D{\'\i}az~Baso et~al.(2022)D{\'\i}az~Baso, Asensio~Ramos, and de~la
  Cruz~Rodr{\'\i}guez]{diaz2022bayesian}
C.~J. D{\'\i}az~Baso, A.~Asensio~Ramos, and J.~de~la Cruz~Rodr{\'\i}guez.
\newblock Bayesian stokes inversion with normalizing flows.
\newblock \emph{A\&A}, 659:\penalty0 A165, 2022.

\bibitem[{Fontenla} et~al.(1991){Fontenla}, {Avrett}, and
  {Loeser}]{fontenla1991}
J.~M. {Fontenla}, E.~H. {Avrett}, and R.~{Loeser}.
\newblock {Energy Balance in the Solar Transition Region. II. Effects of
  Pressure and Energy Input on Hydrostatic Models}.
\newblock \emph{\apj}, 377:\penalty0 712, Aug. 1991.
\newblock \doi{10.1086/170399}.

\bibitem[{Fontenla} et~al.(1993){Fontenla}, {Avrett}, and
  {Loeser}]{fontenla1993}
J.~M. {Fontenla}, E.~H. {Avrett}, and R.~{Loeser}.
\newblock {Energy Balance in the Solar Transition Region. III. Helium Emission
  in Hydrostatic, Constant-Abundance Models with Diffusion}.
\newblock \emph{ApJ}, 406:\penalty0 319, Mar. 1993.
\newblock \doi{10.1086/172443}.

\bibitem[{Guerreiro} et~al.(2024){Guerreiro}, {Janett}, {Riva}, {Benedusi}, and
  {Belluzzi}]{guerreiro2024}
N.~{Guerreiro}, G.~{Janett}, S.~{Riva}, P.~{Benedusi}, and L.~{Belluzzi}.
\newblock {Modeling the scattering polarization in the solar Ca I 4227{\r{A}}
  line with angle-dependent PRD effects and bulk velocities}.
\newblock \emph{\aap}, 683:\penalty0 A207, Mar. 2024.
\newblock \doi{10.1051/0004-6361/202346399}.

\bibitem[{Janett} et~al.(2021{\natexlab{a}}){Janett}, {Ballester}, {Guerreiro},
  {Riva}, {Belluzzi}, {del Pino Alem{\'a}n}, and {Bueno}]{janett2021a}
G.~{Janett}, E.~A. {Ballester}, N.~{Guerreiro}, S.~{Riva}, L.~{Belluzzi},
  T.~{del Pino Alem{\'a}n}, and J.~T. {Bueno}.
\newblock {Modeling the scattering polarization of the solar Ca I 4227 {\r{A}}
  line with angle-dependent partial frequency redistribution}.
\newblock \emph{\aap}, 655:\penalty0 A13, Nov. 2021{\natexlab{a}}.
\newblock \doi{10.1051/0004-6361/202141549}.

\bibitem[{Janett} et~al.(2021{\natexlab{b}}){Janett}, {Benedusi}, {Belluzzi},
  and {Krause}]{janett2021b}
G.~{Janett}, P.~{Benedusi}, L.~{Belluzzi}, and R.~{Krause}.
\newblock {Numerical solutions to linear transfer problems of polarized
  radiation. I. Algebraic formulation and stationary iterative methods}.
\newblock \emph{A\&A}, 655:\penalty0 A87, Nov. 2021{\natexlab{b}}.
\newblock \doi{10.1051/0004-6361/202141237}.

\bibitem[Janett et~al.(2024)Janett, Benedusi, and Riva]{janett2024numerical}
G.~Janett, P.~Benedusi, and F.~Riva.
\newblock Numerical solutions to linear transfer problems of polarized
  radiation-iv. efficient preconditioning in a physics-based framework.
\newblock \emph{A\&A}, 682:\penalty0 A68, 2024.

\bibitem[{Janett} et~al.(2025){Janett}, {Mili{\'c}}, {Riva}, and
  {Belluzzi}]{janett2025}
G.~{Janett}, I.~{Mili{\'c}}, F.~{Riva}, and L.~{Belluzzi}.
\newblock {An inversion approach to retrieve the vector magnetic field from
  scattering polarization in strong solar resonance lines}.
\newblock \emph{\aap}, 701:\penalty0 A80, Sept. 2025.
\newblock \doi{10.1051/0004-6361/202555911}.

\bibitem[{Janett} et~al.(2026){Janett}, {Zeuner}, {Mili{\'c}}, and
  {Belluzzi}]{janett2026}
G.~{Janett}, F.~{Zeuner}, I.~{Mili{\'c}}, and L.~{Belluzzi}.
\newblock {Solar magnetic field stratification from Ca I 4227 {\r{A}}
  spectropolarimetric inversions}.
\newblock \emph{\aap}, 707:\penalty0 L9, Mar. 2026.
\newblock \doi{10.1051/0004-6361/202659064}.

\bibitem[{Landi Degl'Innocenti} and {Landolfi}(2004)]{LL04}
E.~{Landi Degl'Innocenti} and M.~{Landolfi}.
\newblock \emph{{Polarization in Spectral Lines}}, volume 307 of \emph{ASSL}.
\newblock Dordrecht: Kluwer, Aug. 2004.
\newblock \doi{10.1007/978-1-4020-2415-3}.

\bibitem[Li et~al.(2022)Li, {del Pino Alem{\'a}n}, {Trujillo Bueno}, and
  Casini]{li2022}
H.~Li, T.~{del Pino Alem{\'a}n}, J.~{Trujillo Bueno}, and R.~Casini.
\newblock Tic: A stokes inversion code for scattering polarization with partial
  frequency redistribution and arbitrary magnetic fields.
\newblock \emph{ApJ}, 933:\penalty0 145, 2022.
\newblock \doi{10.3847/1538-4357/ac745c}.

\bibitem[Li et~al.(2024)Li, {del Pino Alem{\'a}n}, and {Trujillo
  Bueno}]{Li2024}
H.~Li, T.~{del Pino Alem{\'a}n}, and J.~{Trujillo Bueno}.
\newblock Full stokes-vector inversion of the solar mg~ii h and k lines.
\newblock \emph{ApJ}, 975:\penalty0 110, 2024.
\newblock \doi{10.3847/1538-4357/ad7954}.

\bibitem[{Osborne} et~al.(2019){Osborne}, {Armstrong}, and
  {Fletcher}]{osborne2019}
C.~M.~J. {Osborne}, J.~A. {Armstrong}, and L.~{Fletcher}.
\newblock {RADYNVERSION: Learning to Invert a Solar Flare Atmosphere with
  Invertible Neural Networks}.
\newblock \emph{\apj}, 873\penalty0 (2):\penalty0 128, Mar. 2019.
\newblock \doi{10.3847/1538-4357/ab07b4}.

\bibitem[Ramelli et~al.(2010)Ramelli, Balemi, Bianda, Defilippis, Gamma,
  Hagenbuch, Rogantini, Steiner, and Stenflo]{ramelli2010zimpol}
R.~Ramelli, S.~Balemi, M.~Bianda, I.~Defilippis, L.~Gamma, S.~Hagenbuch,
  M.~Rogantini, P.~Steiner, and J.~O. Stenflo.
\newblock Zimpol-3: a powerful solar polarimeter.
\newblock In \emph{Ground-based and Airborne Instrumentation for Astronomy
  III}, volume 7735, pages 778--789. SPIE, 2010.

\bibitem[{Rees} and {Saliba}(1982)]{rees1982}
D.~E. {Rees} and G.~J. {Saliba}.
\newblock {Non-LTE resonance line polarization with partial redistribution
  effects}.
\newblock \emph{\aap}, 115\penalty0 (1):\penalty0 1--7, Nov 1982.

\bibitem[{Riva} et~al.(2023){Riva}, {Guerreiro}, {Janett}, {Rossinelli},
  {Benedusi}, {Krause}, and {Belluzzi}]{riva2023}
S.~{Riva}, N.~{Guerreiro}, G.~{Janett}, D.~{Rossinelli}, P.~{Benedusi},
  R.~{Krause}, and L.~{Belluzzi}.
\newblock {Assessment of the CRD approximation for the observer's frame
  R$^{III}$ redistribution matrix}.
\newblock \emph{A\&A}, 679:\penalty0 A87, Nov. 2023.
\newblock \doi{10.1051/0004-6361/202346615}.

\bibitem[{\v{S}}t{\v{e}}p{\'a}n et~al.(2022){\v{S}}t{\v{e}}p{\'a}n, {del Pino
  Alem{\'a}n}, and {Trujillo Bueno}]{Stepan2022}
J.~{\v{S}}t{\v{e}}p{\'a}n, T.~{del Pino Alem{\'a}n}, and J.~{Trujillo Bueno}.
\newblock Novel framework for the three-dimensional nlte inverse problem.
\newblock \emph{A\&A}, 659:\penalty0 A137, 2022.
\newblock \doi{10.1051/0004-6361/202142079}.

\bibitem[{Trujillo Bueno} and {del Pino Alem{\'a}n}(2022)]{trujillo_bueno2022}
J.~{Trujillo Bueno} and T.~{del Pino Alem{\'a}n}.
\newblock {Magnetic Field Diagnostics in the Solar Upper Atmosphere}.
\newblock \emph{\araa}, 60:\penalty0 415--453, Aug. 2022.
\newblock \doi{10.1146/annurev-astro-041122-031043}.

\bibitem[{Uitenbroek}(2001)]{uitenbroek2001}
H.~{Uitenbroek}.
\newblock {Multilevel Radiative Transfer with Partial Frequency
  Redistribution}.
\newblock \emph{\apj}, 557\penalty0 (1):\penalty0 389--398, Aug. 2001.
\newblock \doi{10.1086/321659}.

\bibitem[{{\v{S}}t{\v{e}}p{\'a}n} and {Trujillo Bueno}(2013)]{stepan2013}
J.~{{\v{S}}t{\v{e}}p{\'a}n} and J.~{Trujillo Bueno}.
\newblock {PORTA: A three-dimensional multilevel radiative transfer code for
  modeling the intensity and polarization of spectral lines with massively
  parallel computers}.
\newblock \emph{A\&A}, 557:\penalty0 A143, Sept. 2013.
\newblock \doi{10.1051/0004-6361/201321742}.

\end{thebibliography}

\onecolumn
\begin{appendix}
\section{Normalization of the inputs and targets}
\label{app:norm}

We replace each quantity $x$ (a Stokes parameter, a feature, or a target) by
\begin{equation}\label{eq:norm}
  \tilde x=\frac{x-m_x}{s_x+\epsilon},
\end{equation}
where $m_x$ and $s_x$ are its mean and standard deviation on the training set, and $\epsilon=10^{-8}$ avoids a division by zero for the quantities that are constant, such as the bulk velocities in the datasets where they are set to zero. 
We use the same normalization procedure for the test set and the validation set.
In the main text, the tilde notation is dropped for simplicity, and the inputs and targets are normalized. 
Each of the $13$ injected features and each target is characterized by its own mean and standard deviation over the $N$ training samples, namely, $m_x=\frac{1}{N}\sum_i x^{(i)}$ and $s_x^2=\frac{1}{N}\sum_i\bigl(x^{(i)}-m_x\bigr)^2$.
On the other hand, for each Stokes parameter $p\in\{I,Q/I,U/I,V/I\}$,
the same mean and standard deviation are used across all
samples and $N_\lambda=73$ wavelengths
\begin{equation}
  m_p=\frac{1}{N N_\lambda}\sum_{i=1}^{N}\sum_{j=1}^{N_\lambda} S_p^{(i)}(\lambda_j),\qquad
  s_p^2=\frac{1}{N N_\lambda}\sum_{i=1}^{N}\sum_{j=1}^{N_\lambda}\bigl(S_p^{(i)}(\lambda_j)-m_p\bigr)^2,\quad\text{with}\qquad S_p(\lambda_j)\in\bm{S},
\end{equation}
ensuring that the relative shape of each profile is preserved
during normalization.
The network-predicted mean $\hat{y}_n$ and standard deviation $\sigma_n$ of target $n$ are  expressed in normalized units. They are converted to physical units by inverting the normalization of Eq.~(\ref{eq:norm}): the predicted value is $s_n\hat{y}_n+m_n$, with uncertainty $s_n\sigma_n$.
If noise is included, the statistics of the Stokes parameters and injected features are computed from the noisy training set, thus reflecting the data actually seen by the network during training.

\section{Spatial distribution of network reliance on injected features}
\label{app:featmaps}

\begin{figure*}[t]
  \centering
  \includegraphics[width=\textwidth]{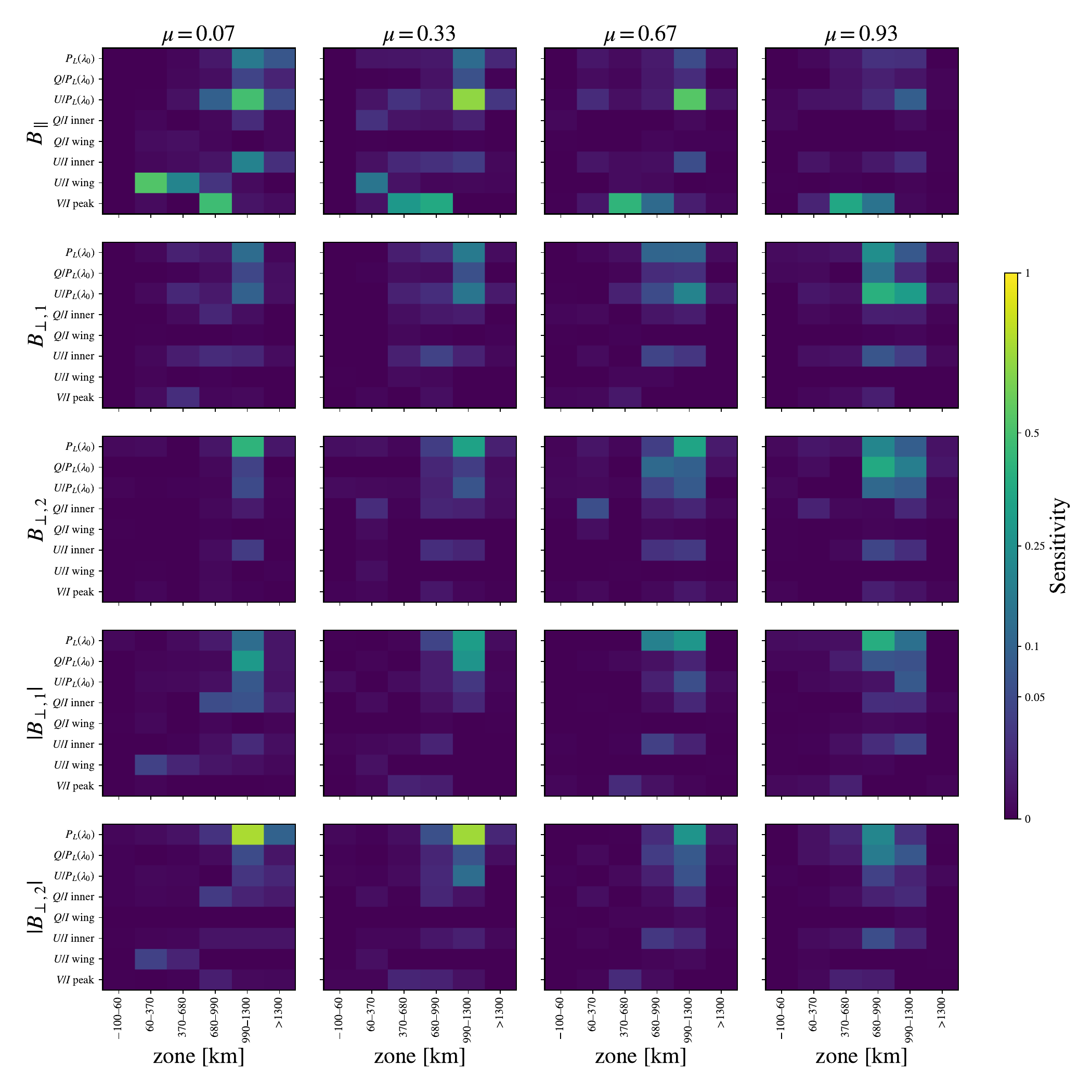}
  \caption{Sensitivity of the baseline networks to each of the 13 features of Sect.~\ref{sec:wfa} (rows of each panel), for $B_\parallel$ (top),  and transverse components, both in the signed (first and second row) and unsigned setting (last two rows), for the four LOSs $(\mu,\pi/16)$. The sensitivity is measured as the increase of the RMSE of the network on the test set when the values of the feature are randomly permuted among the samples, with the rest of the input unchanged, divided by $5$~G.  Only the features on the red side of the line center are shown, the blue-side ones being very similar. The color scale uses a power law.}
  \label{fig:featmaps}
\end{figure*}

Figure~\ref{fig:featmaps} provides an overview of the contribution of each injected feature (see Sect.~\ref{sec:wfa}) to the inference of each magnetic field component in each zone.
For each LOS, we show values obtained with a permutation test on the test set with noisy profiles ($\delta=0.015\%$).
Namely, the RMSE of each component in each zone is first computed on the test set. Then the values of one feature are randomly permuted across the test samples, while the Stokes profiles and the other $12$ features of each sample are kept unchanged.
This breaks the correspondence between the permuted feature and the rest of the input.
The RMSE is then recomputed using the same network without retraining.
Finally, the increase in RMSE is averaged over $5$ random permutations and divided by the RMSE of the guess-the-mean predictor of $5$~G, so that a value of $1$ indicates a complete loss of predictive information.
This procedure is repeated independently for each injected feature, magnetic field component, and zone.
We note that these quantities measure the extent to which the trained network relies on each feature, rather than the information that the feature contains.
When multiple features carry redundant information, as is the case for those on the blue and red sides of the line center, the network can rely on the remaining features when one is permuted, thus underestimating the information contained in the permuted feature. 

The maps presented in Fig.~\ref{fig:featmaps} show that the  inference of $\bm{B}_\parallel$ in the zone $990$--$1300$~km relies on the line-center features (mainly $U/P_L$), consistently with a Hanle sensitivity;
in the zones between $60$ and $680$~km for $\mu\le0.33$ relies on the wing features of $U/I$, suggesting a sensitivity to magneto-optical effects; in the zones $370$--$990$~km the network relies on the $V/I$ peak,  indicating the expected Zeeman sensitivity.
The inference of $\bm{B}_\perp$ in the zones between $680$ and $1300$km primarily relies on the line-center features $P_L$, $Q/P_L$, and $U/P_L$, and to a lesser extent, on the inner-extrema features of $U/I$ and $Q/I$, suggesting a sensitivity to the Hanle effect.
The inference of the unsigned components of $\bm{B}_\perp$
in the zones close to 1000 km can  be effectively inferred from the line-center polarization features 
(especially for $\mu\leq0.33$), since using absolute values removes the sign ambiguity of the Hanle effect.

\section{Scatter plots of the inferred field}
\label{app:scatter}

\begin{figure*}[t]
  \centering
  \includegraphics[width=\textwidth]{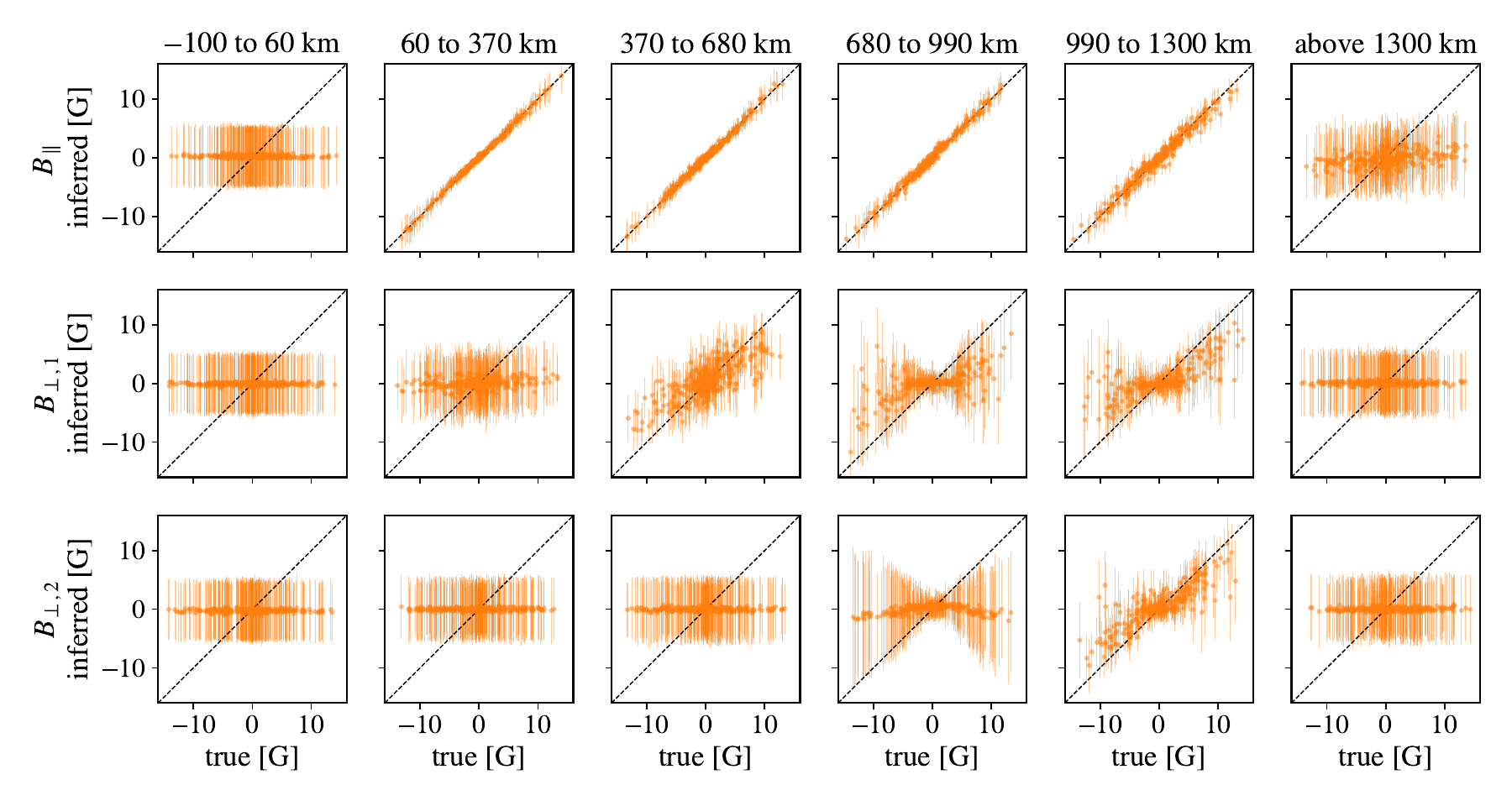}
  \caption{Scatter plots of inferred against true values of the magnetic field components (different rows) for the six zones (different columns), for the LOS $(\mu,\chi)=(0.07,\pi/16)$.
  The bars are the predicted standard deviation, and the dashed line is the identity.}
  \label{fig:scatter_007}
\end{figure*}

\begin{figure*}[t]
  \centering
  \includegraphics[width=\textwidth]{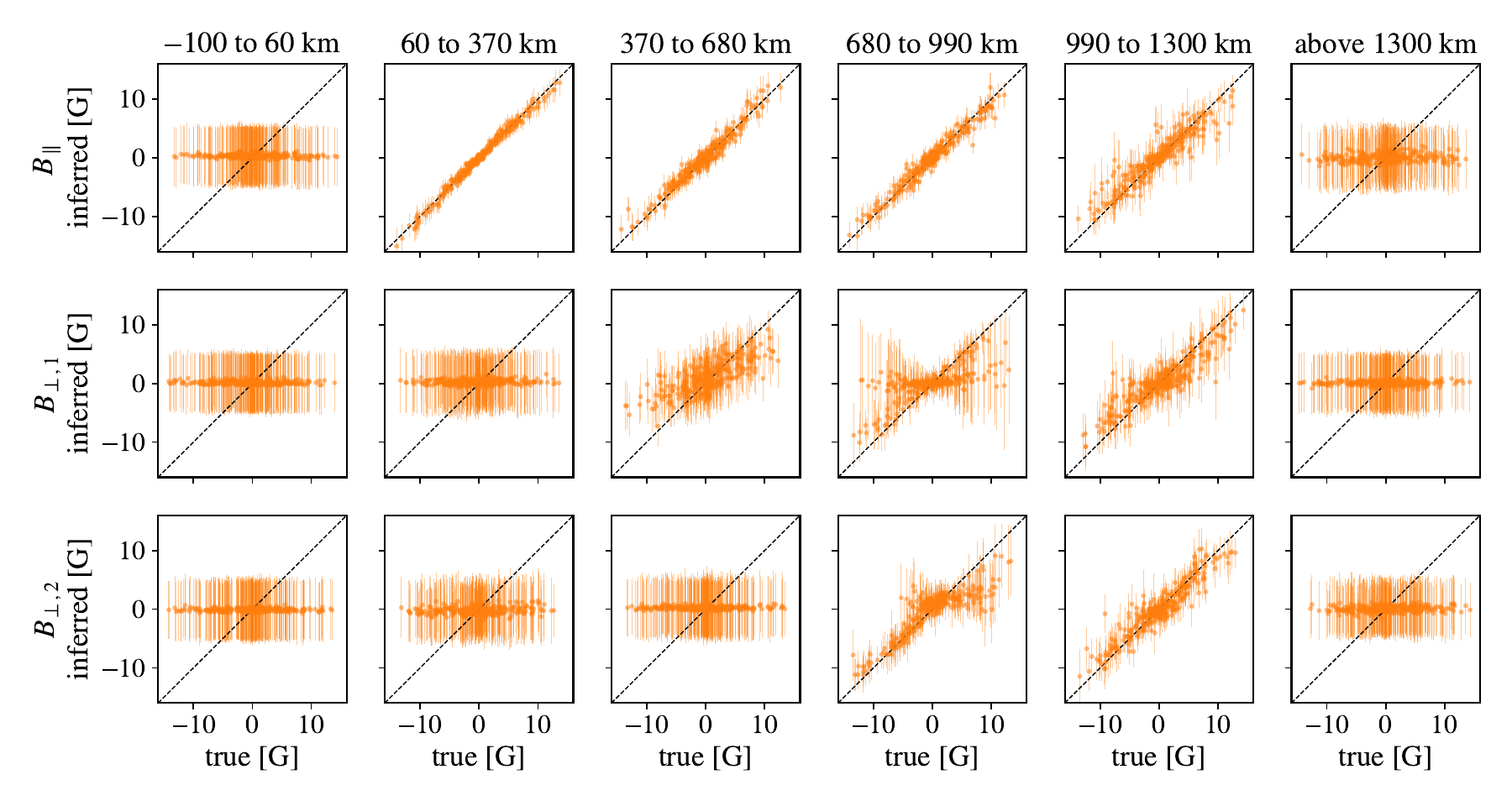}
  \caption{Same as Fig.~\ref{fig:scatter_007}, but for the LOS $(\mu,\chi)=(0.33,\pi/16)$.}
  \label{fig:scatter_033}
\end{figure*}

\begin{figure*}[t]
  \centering
  \includegraphics[width=\textwidth]{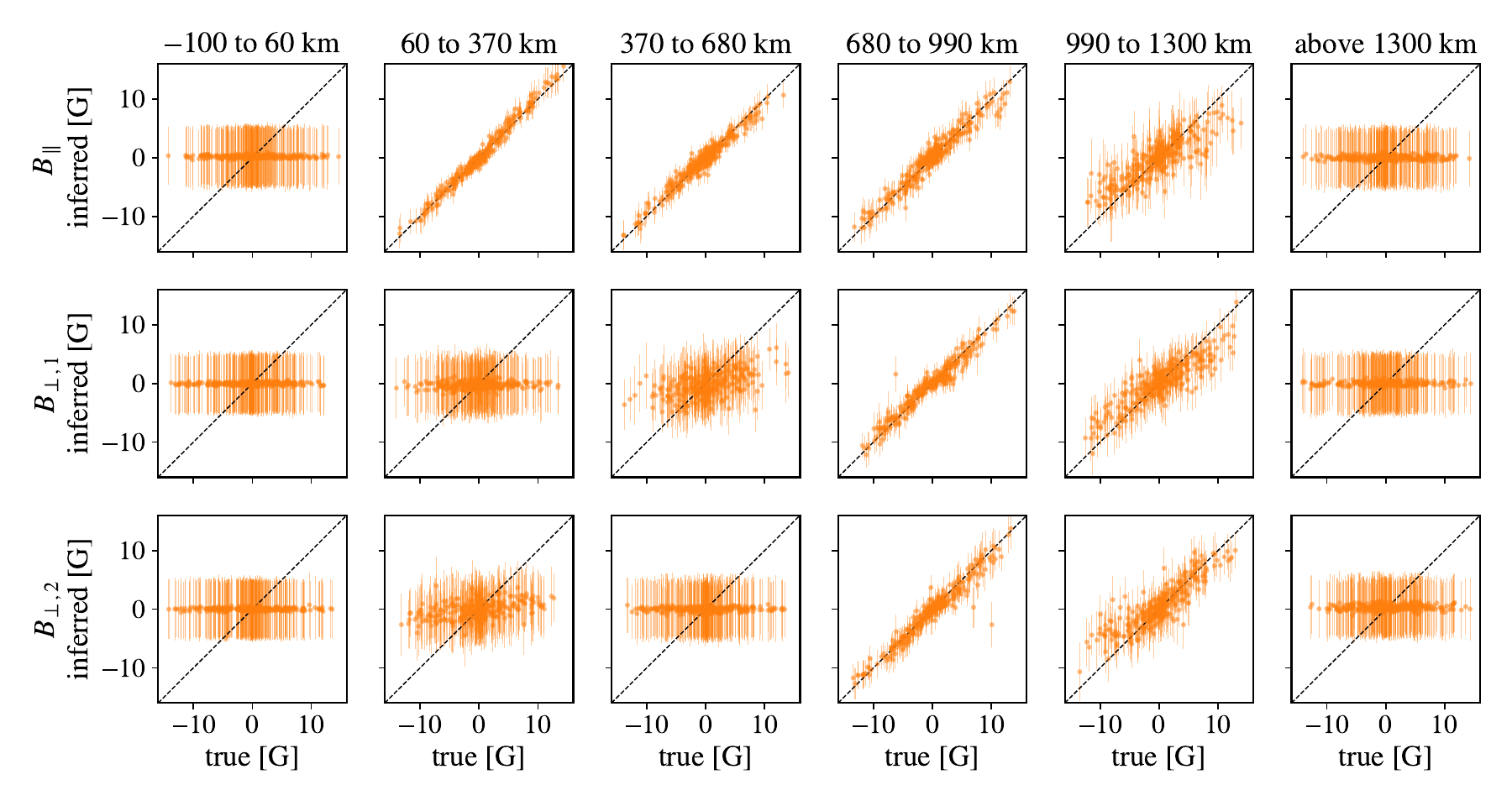}
  \caption{Same as Fig.~\ref{fig:scatter_007}, but for the LOS $(\mu,\chi)=(0.67,\pi/16)$.}
  \label{fig:scatter_067}
\end{figure*}

\begin{figure*}[t]
  \centering
  \includegraphics[width=\textwidth]{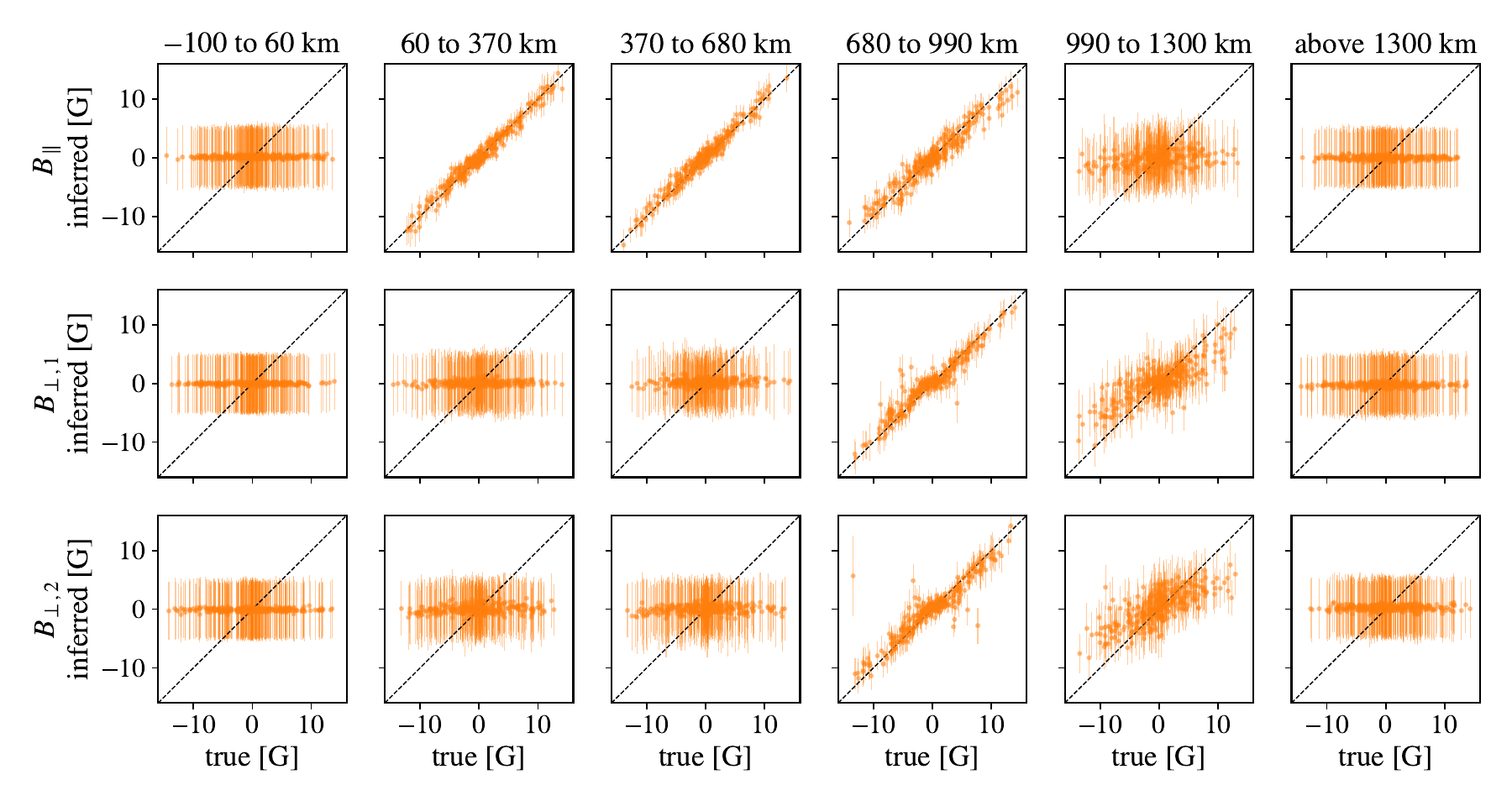}
  \caption{Same as Fig.~\ref{fig:scatter_007}, but for the LOS $(\mu,\chi)=(0.93,\pi/16)$.}
  \label{fig:scatter_093}
\end{figure*}

Figures~\ref{fig:scatter_007}--\ref{fig:scatter_093} show the
inferred values of each $\bm{B}$ component in each zone against the corresponding true values, together with the predicted standard deviations, for the first $300$ samples of the test set.
We considered the baseline network trained and tested with 13 injected features on noisy profiles with $\delta=0.015\%$,
in the absence of bulk velocities.

In the zones between 680 and 1300 km, for $\mu\leq0.33$, the predicted standard deviation of the $\bm{B}_\perp$ components grows with the modulus of the true field, resulting in the bow-tie shape of the error bars, cf. Fig.~\ref{fig:scatter_007}. %
In such cases, the posterior is concentrated around the two values $\pm|B_{\perp,1}|$ (or $\pm|B_{\perp,2}|$), which a single Gaussian can only describe with a mean close to zero and a standard deviation of the order of $|B_\perp|$.
The bow-tie shape thus indicates that the network identifies the absolute value of the $\bm{B}_\perp$ components but not their sign. Consistent with this, the bow-tie shape disappears for unsigned quantities, as shown in Fig.~\ref{fig:abs_scatter}.

\end{appendix}

\end{document}